\documentclass[a4paper,UKenglish,cleveref, autoref, thm-restate,nolineno]{socg-lipics-v2021}
\usepackage{bm}
\usepackage{graphicx}
\usepackage{subcaption}
\usepackage{lscape}

\newcommand{\homeo}{\Lambda}

\newcommand{\aone}{\kappa}
\newcommand{\atwo}{\sigma}
\newcommand{\bone}{\psi}
\newcommand{\btwo}{\phi}

\title{Integral Fr\'echet Distances for Surfaces} 

\titlerunning{Integral Fr\'echet Distances for Surfaces} %TODO optional, please use if title is longer than one line

\author{Chun Sen Liu}{Department of Mechanical Engineering, Pennsylvania State University, University Park, Pennsylvania, 16801, United States of America}{cpl5586@psu.edu}{https://orcid.org/0000-0002-5909-8458}{}

\author{David M. Williams}{Department of Mechanical Engineering and Department of Mathematics, Pennsylvania State University, University Park, Pennsylvania, 16801, United States of America}{david.m.williams@psu.edu}{https://orcid.org/0009-0009-9137-1416}{}

\Copyright{C. Liu and D. M. Williams} %TODO mandatory, please use full first names. LIPIcs license is "CC-BY";  http://creativecommons.org/licenses/by/3.0/

\authorrunning{C. Liu and D. M. Williams} %TODO mandatory. First: Use abbreviated first/middle names. Second (only in severe cases): Use first author plus 'et al.'

% mandatory: Please choose ACM 2012 classifications from https://www.acm.org/publications/class-2012 or https://dl.acm.org/ccs/ccs_flat.cfm . E.g., cite as "General and reference $\rightarrow$ General literature" or \ccsdesc[100]{General and reference~General literature}. 

 %TODO mandatory; please add comma-separated list of keywords

\EventEditors{John Q. Open and Joan R. Access}
\EventNoEds{2}
\EventLongTitle{43rd International Symposium on Computational Geometry (SoCG 2027)}
\EventShortTitle{SoCG 2027}
\EventAcronym{SoCG}
\EventYear{2027}
\EventDate{June 21, 2027}
\EventLocation{Bengaluru, India}
\EventLogo{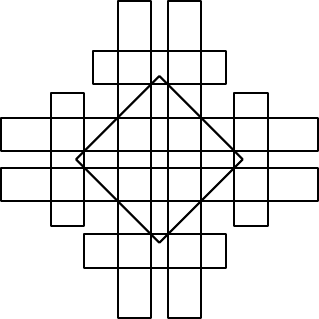}
\SeriesVolume{????}

\begin{document}

\maketitle

% \setcounter{tocdepth}{2}
% \tableofcontents

\begin{abstract}
Our objective is to measure the \emph{difference} or \emph{dissimilarity} between parametric surfaces in $\mathbb{R}^3$. Naturally, we seek to preserve topological correspondence between the surfaces, and avoid overly penalizing outliers. With this in mind, the purpose of the present paper is to develop and compare two formulations for the continuous integral Fr\'echet distance between surfaces. Due to the computational complexity of the problem, we assume that the surfaces are parameterized by speed-constrained orientation-preserving homeomorphisms. Under these conditions, we prove that our first formulation of the integral Fr\'echet distance satisfies a \emph{hybrid} triangle inequality, and that our second formulation satisfies an \emph{additive-offset} triangle inequality. Therefore, both formulations satisfy the (weakened) mathematical requirements of a metric. In addition to the theoretical analysis, we implement and evaluate the integral distances in a series of numerical experiments. These experiments verify that both triangle inequalities hold. Based on this work, we believe that the proposed integral distances provide a new, promising approach for comparing parametric surfaces.
\end{abstract}

\section{Introduction}

Comparing the shape and topology of surfaces in $\mathbb{R}^3$ is a foundational problem in fields such as medical imaging and computer-aided design (CAD). The core challenge is measuring how close two surfaces are in physical space, independent of how each surface is parameterized, while preserving topological correspondence and consistent orientation. In medical imaging, reconstructing the cerebral cortex converts volumetric magnetic resonance imaging (MRI) data into triangulated surface models of the inner and outer cortical boundaries, using image intensities and surface normals to control smoothness~\cite{dale1999cortical}. Comparing brain surfaces across patients requires intact topology so corresponding regions can be mapped one-to-one~\cite{fischl1999high}. Validating MRI reconstructions against manual annotations also demands accurate comparison of anatomical boundaries~\cite{taha2015metrics,maier2024metrics}. Similar challenges arise in CAD, where boundary-representation models often suffer from surface fragmentation, i.e. large surfaces divided into many small patches. Surfaces also frequently include manufacturing features such as bolts, flanges, or holes that are unnecessary for analysis~\cite{gammon2018review}. If one leaves these fragmented patches and additional features in place, this can cause excessive mesh refinement and impede physics simulations~\cite{slotnick2014cfd,park2021boundary}. Simplifying the CAD models through surface refitting and defeaturing requires comparing the original and refitted surfaces. Furthermore, CAD surfaces also carry surface orientation information that must stay consistent when refitting and joining adjacent faces~\cite{park2021boundary}.

Historically, efforts to measure surface similarity have relied on pointwise distances, most notably the Hausdorff and Fr\'echet distances. The Hausdorff distance between two surfaces is the maximum distance from a point on either surface to the closest point on the other~\cite{hausdorff1914}. However, it treats each surface as an unordered set of points; therefore it remains invariant to reparameterization and ignores surface topology altogether. In contrast, the Fr\'echet distance~\cite{frechet1924distance} is defined as the infimum of the maximum distance between corresponding points on two surfaces, taken over all orientation-preserving homeomorphic reparameterizations of the surfaces. We prefer the Fr\'echet distance because it maintains a degree of topological correspondence---allowing us to compare corresponding portions between different surfaces. 

Before proceeding further, let us briefly consider the concept of \emph{topological correspondence} in more detail. Suppose we consider the Fr\'echet distance between curves: we are concerned with traversing the curves, and comparing sections of the curves with one another in a strictly ordered fashion. In this case, the direction in which we traverse the curve is enforced by a monotonicity constraint on the parameterizations and reparameterizations of the curves. In a similar fashion, when measuring distances between surfaces, we are concerned with \emph{traversing the surfaces}, and comparing patches of the surfaces with one another in a partially ordered fashion. We seek to navigate the surfaces in a consistent way, which maintains the same directivity for corresponding patches. Moreover, monotonicity in the curve setting is replaced with orientability in the surface setting. Here, the parameterizations and reparameterizations of surfaces must be orientation-preserving, in the sense that they have positive Jacobian determinants, thereby maintaining consistency between the local coordinate systems defined on surface patches.

Extending the Fr\'echet distance to surfaces introduces significant computational challenges. For triangulated surfaces, computing the Fr\'echet distance over orientation-preserving homeomorphisms is NP-hard~\cite{godau1999complexity}. Although the distance is upper semi-computable~\cite{alt2010can,buchin2007computability}, whether the decision problem is decidable or in NP is not known~\cite{buchin2017computing}. In order to make the problem computationally tractable, Alt and Buchin~\cite{alt2010can} analyzed a weak variant of the Fr\'echet distance based on surjective continuous maps, which allow folding and overlap. This weak variant is computable in polynomial time for triangulated surfaces via four-dimensional free-space diagrams. However, it sacrifices one-to-one topological correspondence and consistent orientation. Moreover, whether the weak Fr\'echet distance satisfies the triangle inequality is not established, as the curve proof does not immediately extend to higher dimensions~\cite{buchin2007computability}. Under the strong formulation, the problem is generally NP-hard, including for polygons with holes, folded polygons, terrains, and real-valued surfaces~\cite{buchin2010frechet,buchin2017computing}. Known algorithms with provable guarantees are limited to special cases, such as exact polynomial-time algorithms for simple polygons~\cite{buchin2008computing} and approximation algorithms for restricted classes of triangulated surfaces~\cite{nayyeri2016computing}. General, non-triangulated parametric surfaces remain largely unaddressed by existing algorithms.

Beyond these computational barriers, pointwise distances suffer from a fundamental geometric limitation: they effectively act as outlier detectors. Cortical reconstructions can develop localized errors~\cite{fischl2001automated}, and biomedical validation datasets can contain outliers and high boundary variability across annotators~\cite{reinke2024understanding}. Because pointwise distances such as the Hausdorff distance heavily penalize these isolated errors, recent validation guidelines recommend outlier-robust measures such as the Normalized Surface Distance~\cite{maier2024metrics}, but these measures do not enforce topological correspondence. Similarly, CAD surfaces often contain localized gaps, cusps, and sliver faces~\cite{gammon2018review,park2021boundary}. Under a pointwise distance, any outlier inflates the measured distance and ignores close alignment everywhere else, making a local error indistinguishable from an overall geometric mismatch. In order to reduce this sensitivity while retaining topological correspondence and consistent orientation, a natural alternative is to consider average distances or integral distances between surfaces.

Efforts to develop average distances between curves have resulted in several formulations: these include both discrete~\cite{sakoe1978dynamic} and continuous DTW~\cite{buchin2026fundamentals,Buchin_Nusser_Wong_2025,klaren2020continuous}, the average Hausdorff distance~\cite{gerstl2011finding}, the discrete average Fr\'echet~\cite{mascret2006coastline} distance, and the continuous integral Fr\'echet distance~\cite{brakatsoulas2005map}. A detailed discussion of these distances appears in the Introduction of~\cite{liu2027new}. For the purposes of this paper, we are primarily concerned with the integral Fr\'echet distance.

In the curve setting, the integral Fr\'echet distance has already been established as a viable alternative to the pointwise formulation. Brakatsoulas et al.~\cite{brakatsoulas2005map} introduced the continuous integral Fr\'echet distance for curves by replacing the pointwise maximum with an arc-length weighted integral along monotonically increasing reparameterizations. However, unlike the standard Hausdorff and Fr\'echet distances, integral distances do not automatically satisfy the triangle inequality. In particular, Buchin showed that several integral Fr\'echet distances for curves do not satisfy the triangle inequality~\cite{buchin2007computability}. More recently, Liu and Williams~\cite{liu2027new} addressed this issue for curves by constraining the traversal speeds of the reparameterizations. Under these speed limits, they proved that the integral Fr\'echet distance of Brakatsoulas et al. satisfies a hybrid triangle inequality. Furthermore, they introduced a new integral formulation that satisfies an additive-offset triangle inequality alongside the remaining metric requirements. Despite this progress for curves, extending the integral Fr\'echet distance to parameteric surfaces appears to be an open research endeavor.

In this paper, we extend the integral Fr\'echet distance framework of Liu and Williams from curves to surfaces. Our primary contributions are fourfold:
\begin{enumerate}
    \item We introduce two new continuous integral Fr\'echet distances for surfaces,
    \item We define a space of orientation-preserving homeomorphisms constrained by surface-traversal speed limits,
    \item We prove that both integral Fr\'echet distance formulations satisfy variants of the triangle inequality,
    \item We provide numerical experiments which verify that the theoretical results are correct.
\end{enumerate}

The remainder of this paper is organized in the following manner. Section~\ref{sec:preliminaries} establishes the preliminary notation associated with the continuous Fr\'echet distance between surfaces, and reviews the mathematical and numerical requirements of a metric. Section~\ref{sec:integral_distances} introduces formulations~I and~II of the integral Fr\'echet distance for surfaces, as well as  constraints on the reparameterization space. Section~\ref{sec:metric_analysis} analyzes the metric properties of both formulations, and presents proofs that they satisfy variants of the triangle inequality. Section~\ref{sec:numerical_results} presents numerical results which confirm that the variants of the triangle inequality are satisfied. Finally, we provide some concluding remarks in Section~\ref{sec:conclusion}.

\section{Preliminaries}
\label{sec:preliminaries}

In this section, we introduce the classical definition for the Fr\'echet distance between surfaces. In addition, we note that not all \emph{distance measures} are metrics. We review the mathematical and numerical requirements which must be satisfied for a distance measure to be considered a metric. 

\subsection{Pointwise Fr\'echet Distance}
In what follows, we provide a brief overview of the Fr\'echet distance between continuous surfaces $f$ and $g$. We note that Alt and Buchin introduce an alternative, discrete Fr\'echet distance between triangulated surfaces in~\cite{alt2010can}. We omit this definition from the present paper, and focus on the continuous definition due to its relevance for the applications that interest us. 

Let us consider the space of smooth surfaces $\mathcal{S}$, which map $[0,1]^2 \rightarrow \mathbb{R}^n$. Furthermore,  consider two surfaces $f(s,t) \in \mathcal{S}$ and $g(s,t) \in \mathcal{S}$. The continuous Fr\'echet distance between these surfaces can be formulated as follows
\begin{align*}
   \nonumber d_F(f,g) = \inf_{\alpha,\beta \in \Gamma} \sup_{(s,t) \in [0,1]^2} \left\|f(\alpha(s,t)) - g(\beta(s,t)) \right\|,
\end{align*}
where $\alpha(s,t)$ and $\beta(s,t)$ are orientation preserving maps from $[0,1]^2$ to $[0,1]^2$, and $\Gamma$ is the space of all orientation-preserving homeomorphisms from $[0,1]^2$ to $[0,1]^2$.

\subsection{Mathematical Requirements}
\label{sec:distance_requirements}

Let us review the mathematical requirements of a metric. In order to proceed, consider the surfaces $f(s,t)\in\mathcal{S}$, $g(s,t)\in\mathcal{S}$, and $h(s,t)\in\mathcal{S}$. For these surfaces, a metric $d(\cdot,\cdot)$ must satisfy the following axioms:

\begin{itemize}
    \item $d(f,g) \geq 0 \qquad \qquad \qquad \qquad \qquad \qquad \qquad \;$   (non-negativity)
    \item $d(f,g) = d(g,f) \qquad \qquad \qquad  \qquad \qquad \qquad$  (symmetry)
    \item $d(f,g) = 0 \iff f \simeq g \qquad \qquad \qquad \qquad \quad$ (identity of indiscernibles)
    \item $d(f, h) \leq d(f, g) + d(g, h)  \qquad \qquad \qquad \qquad$ (triangle inequality).
\end{itemize}

Usually, the requirements of non-negativity, symmetry, and the identity of indiscernibles are easy to satisfy. However, the triangle inequality requires closer examination. 

\subsection{The Triangle Inequality}
Although the triangle inequality is a key requirement of a metric, many distance measures do not satisfy the standard triangle inequality. Instead, they satisfy modified versions of the triangle inequality. In what follows, we introduce several interesting modifications of the triangle inequality.

\subparagraph{Additive-Offset Triangle Inequality} Consider the non-negative offset function $\mathcal{E}(g)\geq0$. One may add this function to the right hand side of the standard triangle inequality,  such that
\begin{align*}
    d(f, h) \leq d(f, g) + d(g, h) + \mathcal{E}(g). 
\end{align*}
The additive-offset modifies the standard triangle inequality by amplifying the right hand side.

\subparagraph{Relaxed Triangle Inequality} Consider a constant $\mathcal{C} \geq 1$. One may scale the right hand side of the standard triangle inequality, such that
\begin{align*}
    d(f, h) \leq \mathcal{C}\left(d(f, g) + d(g, h)\right). 
\end{align*}
The scaling factor amplifies the right hand side and relaxes the inequality.

\subparagraph{Hybrid Triangle Inequality} One may scale the right hand side of the standard triangle inequality by $\mathcal{C}$ \emph{and} add the offset function $\mathcal{E}(g)$, such that
\begin{align*}
    d(f, h) \leq \mathcal{C}\left(d(f, g) + d(g, h)\right) + \mathcal{E}(g).
\end{align*}
We note that the \emph{hybrid} triangle inequality is perhaps the weakest of the inequalities, as it amplifies the right hand side of the standard inequality in two different ways.

%By introducing constant $\mathcal{C}$ and the additive-offset $\mathcal{E}(g)$, the inequality above becomes the \emph{hybrid} triangle inequality.

A useful property that stems from the triangle inequality (or variants thereof) is the ability to reduce the cost of comparisons between members of a set. Evidently, if $d(f,g)$ and $d(g,h)$ are computed, one may estimate $d(f,h)$. Therefore, based on pairwise distances between certain members of a set, one may estimate other pairwise distances. 

\subsection{Numerical Requirements}

Let us review the numerical requirements of a metric. We seek to develop metrics which:

\begin{enumerate}
    \item Are differentiable at every point in their domain, especially at the origin. Many gradient-based optimization methods require differentiability of the objective function.
    \item Are bounded below. Most optimization methods depend on minimizing an objective function. In order to minimize a function, the function must have a lower bound.
    \item Contain a \emph{definite} function. Indefinite functions can be difficult to evaluate numerically. Conversely, integration or summation over strictly positive or negative functions can help one minimize or avoid cancellation errors.
\end{enumerate}

\section{Integral Fr\'echet Distances} 
\label{sec:integral_distances}

In this section, we derive two formulations for the integral Fr\'echet distance between surfaces. Our formulations are both based on the classical definition of the surface integral. 

\subsection{The Surface Integral}

Consider a mapping function $\Theta: \left[0,1\right]^2 \rightarrow \mathbb{R}^m$ with components $\Theta = \left\{\Theta_1, \Theta_2, \ldots, \Theta_m \right\}$. We can re-express the mapping function as $\Theta = \Theta(s,t) =  \left\{\Theta_1(s,t), \Theta_2(s,t), \ldots, \Theta_m(s,t) \right\}$. In addition, we can define a Lipschitz continuous function $F: \mathbb{R}^m \rightarrow \mathbb{R}$, where $F = F(\Theta(s,t))$.  Next, we can formulate the \emph{surface integral} of $F$ as follows
\begin{align*}
    I(F) = \int_{0}^{1} \int_{0}^{1} F(\Theta(s,t)) \sqrt{\det\left( G(\Theta(s,t)) \right)} \, ds \, dt,
\end{align*}
where 
\begin{align*}
    G(\Theta(s,t)) = J(\Theta(s,t))^\top  J(\Theta(s,t)),
\end{align*}
is the \emph{Gram matrix} and 
\begin{align*}
    J(\Theta(s,t)) = \begin{bmatrix} \frac{\partial \Theta_1}{\partial s} & \frac{\partial \Theta_1}{\partial t} \\[1.0ex]
    \frac{\partial \Theta_2}{\partial s} & \frac{\partial \Theta_2}{\partial t} \\[1.0ex]
    \vdots & \vdots \\[1.0ex]
    \frac{\partial \Theta_m}{\partial s} & \frac{\partial \Theta_m}{\partial t} \end{bmatrix},
\end{align*}
is the Jacobian of the mapping function. The interested reader is encouraged to consult Chapters 2 and 3 of~\cite{morgan2016geometric} for more details regarding the construction of  surface integrals for Lipschitz continuous functions.

We seek to apply the surface integral definition (above) to characterize the distance between surfaces $f(s,t) \in \mathcal{S}$ and $g(s,t) \in \mathcal{S}$ which map $[0,1]^2$ to $\mathbb{R}^n$. Evidently, the native parametrization of the surfaces may not be appropriately aligned. Therefore, we seek to characterize the distance between the reparameterized surfaces
\begin{align*}
    f(\alpha(s,t)), \qquad g(\beta(s,t)),
\end{align*}
where $\alpha: [0,1]^2 \rightarrow [0,1]^2$ and $\beta: [0,1]^2 \rightarrow [0,1]^2$ are orientation-preserving homeomorphisms that belong to the space $\Lambda$. We note that $\Gamma$ (from the previous section) and $\Lambda$ are not the same space; in particular, we will place additional constraints on $\Lambda$ in Section~\ref{sec:constraints}. 
% These homeomorphisms can be expressed as follows
% %
% \begin{align}
%     \alpha(s,t) = \begin{bmatrix}
%         \alpha_1(s,t) \\
%         \alpha_2(s,t)
%     \end{bmatrix}, \qquad \beta(s,t) = \begin{bmatrix}
%         \beta_1(s,t) \\
%         \beta_2(s,t)
%     \end{bmatrix}.
% \end{align}

\subsection{Fr\'echet Distance: Formulation I}
\label{sec:dist_1}

In this section, we introduce a new definition for the integral Fr\'echet distance between surfaces. This definition is based on the  surface integral of the difference between parametric surfaces $f(\alpha(s,t))$ and $g(\beta(s,t))$. In particular, we set
\begin{align*}
    F(\Theta(s,t)) = \left\| f(\alpha(s,t)) - g(\beta(s,t)) \right\|,
\end{align*}
and let
\begin{align*}
    \Theta(s,t) = \begin{bmatrix} \alpha(s,t)\\ \beta(s,t) \end{bmatrix} = \begin{bmatrix}
        \alpha_{1}(s,t) \\
        \alpha_{2}(s,t) \\
        \beta_{1}(s,t) \\
        \beta_{2}(s,t)
    \end{bmatrix},
\end{align*}
where $\Theta(s,t)$ maps $[0,1]^2$ to $\mathbb{R}^4$. Thereafter, a natural definition for the integral Fr\'echet distance between surfaces embedded in $\mathbb{R}^n$ is given by
\begin{align}
    \hat{d}_F(f,g) := \inf_{\alpha, \beta \in \Lambda} \int_{0}^{1} \int_{0}^{1} \left\| f(\alpha(s,t)) - g(\beta(s,t)) \right\| \sqrt{ \det\left(G \left( \begin{bmatrix} \alpha(s,t)\\ \beta(s,t) \end{bmatrix} \right)\right)} \, ds \, dt.
    \label{classical_distance}
\end{align}
Furthermore, we have that
\begin{align*}
    J(\Theta(s,t)) = J \left(  \begin{bmatrix} \alpha(s,t)\\ \beta(s,t) \end{bmatrix} \right) = \begin{bmatrix} J(\alpha(s,t))\\ J(\beta(s,t)) \end{bmatrix} =\begin{bmatrix}
        \frac{\partial \alpha(s,t)}{\partial s} & \frac{\partial \alpha(s,t)}{\partial t} \\[1.0ex]
        \frac{\partial \beta(s,t)}{\partial s} & \frac{\partial \beta(s,t)}{\partial t} 
    \end{bmatrix},
\end{align*}
where $J(\alpha(s,t))$ and $J(\beta(s,t)) \in \mathbb{R}^{2\times 2}$. As a result
\begin{align*}
   \nonumber G(\Theta(s,t)) = G \left(  \begin{bmatrix} \alpha(s,t)\\ \beta(s,t) \end{bmatrix} \right) &=  J\left(  \begin{bmatrix} \alpha(s,t)\\ \beta(s,t) \end{bmatrix} \right)^\top  J \left(  \begin{bmatrix} \alpha(s,t)\\ \beta(s,t) \end{bmatrix} \right) \\[1.0ex]
    \nonumber &=J(\alpha(s,t))^\top  J(\alpha(s,t)) + J(\beta(s,t))^\top  J(\beta(s,t))\\[1.0ex]
    &= G(\alpha(s,t)) + G(\beta(s,t)).
\end{align*}
Therefore, the definition in Eq.~\eqref{classical_distance} can be rewritten as 
\begin{align}
    \hat{d}_F(f,g) := \inf_{\alpha, \beta \in \Lambda} \int_{0}^{1} \int_{0}^{1} \left\| f(\alpha(s,t)) - g(\beta(s,t)) \right\| \sqrt{ \det\left( G(\alpha(s,t)) + G(\beta(s,t)) \right)} \, ds \, dt.
    \label{frechet_type_one}
\end{align}

\begin{remark}
The square root term in Eq.~\eqref{frechet_type_one} can be refactored by eliminating the Gram matrix, and introducing Jacobian vectors as follows
\begin{align*}
    \nonumber &\sqrt{ \det\left( G(\alpha(s,t)) + G(\beta(s,t)) \right)} \\[1.0ex]
   \nonumber &= \sqrt{ \left| \frac{\partial}{\partial s} \begin{bmatrix} \alpha(s,t) \\ \beta(s,t) \end{bmatrix} \right|^2 \left| \frac{\partial}{\partial t} \begin{bmatrix} \alpha(s,t) \\ \beta(s,t) \end{bmatrix} \right|^2 - \left( \frac{\partial}{\partial s} \begin{bmatrix} \alpha(s,t) \\ \beta(s,t) \end{bmatrix} \cdot \frac{\partial}{\partial t} \begin{bmatrix} \alpha(s,t) \\ \beta(s,t) \end{bmatrix} \right)^2}, \\[1.0ex]
    &= \sqrt{ \left| \frac{\partial \Theta(s,t)}{\partial s}  \right|^2 \left| \frac{\partial \Theta(s,t)}{\partial t}  \right|^2 - \left( \frac{\partial \Theta(s,t)}{\partial s} \cdot \frac{\partial \Theta(s,t)}{\partial t}  \right)^2}.
\end{align*}
\end{remark}

\subsection{Fr\'echet Distance: Formulation II}
\label{sec:dist_2}

In an alternative fashion, we can consider the following integral Fr\'echet distance
\begin{align}
   \nonumber  \check{d}_{F}(f,g) &:= \inf_{\alpha, \beta \in \Lambda} \Bigg|  \int_{0}^{1} \int_{0}^{1} \left\| f(\alpha(s,t))  \right\|  \sqrt{ \det\left( G(\alpha(s,t)) \right)} \, ds \, dt \\[1.0ex] 
   \nonumber &- \int_{0}^{1} \int_{0}^{1} \left\| g(\beta(s,t)) \right\| \sqrt{ \det\left(G(\beta(s,t)) \right)} \, ds \, dt \Bigg| \\[1.0ex]
    \nonumber &= \inf_{\alpha, \beta \in \Lambda} \Bigg| \int_{0}^{1} \int_{0}^{1} \Bigg( \left\| f(\alpha(s,t))  \right\|  \sqrt{ \det\left( G(\alpha(s,t)) \right)} \\[1.0ex]
    &-  \left\| g(\beta(s,t)) \right\| \sqrt{ \det\left(G(\beta(s,t)) \right)} \Bigg) ds \, dt \Bigg|. 
    \label{frechet_distance_pre}
\end{align}
In contrast to the distance from the previous section, the distance here is based on the difference of surface integrals, as opposed to the  integral of the difference between surfaces.

It turns out, that the integral Fr\'echet distance in Eq.~\eqref{frechet_distance_pre} is not suitable for our purposes. In particular:

\begin{enumerate}
    \item The distance in Eq.~\eqref{frechet_distance_pre} is independent of the reparameterization functions $\alpha(s,t)$ and $\beta(s,t)$. More specifically, the expression inside the infimum of Eq.~\eqref{frechet_distance_pre} can be rewritten such that
    \begin{align*}
        \nonumber  &\left| \int_{0}^{1} \int_{0}^{1} \left( \left\| f(\alpha(s,t))  \right\|  \sqrt{ \det\left( G(\alpha(s,t)) \right)} -  \left\| g(\beta(s,t)) \right\| \sqrt{ \det\left(G(\beta(s,t)) \right)} \right) ds \, dt \right| \\[1.0ex]
        \nonumber &=\left|  \int_{0}^{1} \int_{0}^{1} \left\| f(\alpha(s,t))  \right\|  \sqrt{ \det\left( G(\alpha(s,t)) \right)} \, ds \, dt - \int_{0}^{1} \int_{0}^{1} \left\| g(\beta(s,t)) \right\| \sqrt{ \det\left(G(\beta(s,t)) \right)} \, ds \, dt \right| \\[1.0ex]
        &=\left|  \int_{0}^{1} \int_{0}^{1} \left\| f(U)  \right\| dU - \int_{0}^{1} \int_{0}^{1} \left\| g(V) \right\| dV \right|,
    \end{align*}
    where $U=\alpha(s,t)$, $V=\beta(s,t)$, $dU=\sqrt{\det\left(G(\alpha(s,t))\right)}ds \, dt$, and $dV=\sqrt{\det\left(G(\beta(s,t))\right)}ds \, dt$. 
    %Recall that $\alpha$ and $\beta$ are defined as orientation-preserving homeomorphisms mapping $[0,1]^2\rightarrow[0,1]^2$.
    By performing the change of variables from $s,t$ to $U,V$ (above), we ultimately evaluate the integrals of $f(U)$ and $g(V)$ over a fixed domain, independent of $\alpha(s,t)$ and $\beta(s,t)$. Consequently, the distance itself is independent of $\alpha(s,t)$ and $\beta(s,t)$.

    \item Another problem is the presence of an absolute value function in Eq.~\eqref{frechet_distance_pre}. The absolute value function is non-differentiable at the origin, which can interfere with the progress of  gradient-based optimization techniques. Furthermore, the absolute value of the difference of integrals, which appears in Eq.~\eqref{frechet_distance_pre}, can result in undesirable cancellation errors.
\end{enumerate}
For the two reasons above, we take the upper bound of Eq.~\eqref{frechet_distance_pre} such that 
\begin{align}
    \nonumber  &\left| \int_{0}^{1} \int_{0}^{1} \left( \left\| f(\alpha(s,t))  \right\|  \sqrt{ \det\left( G(\alpha(s,t)) \right)} -  \left\| g(\beta(s,t)) \right\| \sqrt{ \det\left(G(\beta(s,t)) \right)} \right) ds \, dt \right| \\[1.0ex]
    \nonumber &\leq \int_{0}^{1} \int_{0}^{1} \left|  \left\| f(\alpha(s,t))  \right\|  \sqrt{ \det\left( G(\alpha(s,t)) \right)} -  \left\| g(\beta(s,t)) \right\| \sqrt{ \det\left(G(\beta(s,t)) \right)} \right| ds \, dt  \\[1.0ex]
    \nonumber &= \int_{0}^{1} \int_{0}^{1} \left|  \left\| f(\alpha(s,t))    \sqrt{ \det\left( G(\alpha(s,t)) \right)} \right\|-  \left\| g(\beta(s,t))  \sqrt{ \det\left(G(\beta(s,t)) \right)}\right\| \right| ds \, dt  \\[1.0ex]
    &\leq \int_{0}^{1} \int_{0}^{1} \left\| f(\alpha(s,t))    \sqrt{ \det\left( G(\alpha(s,t)) \right)} - g(\beta(s,t))  \sqrt{ \det\left(G(\beta(s,t)) \right)}\right\|ds \, dt
    \label{upper_bound}
\end{align}
where we have used the absolute homogeneity of norms on the third line, and the reverse triangle inequality in Euclidean space on the fourth line. 

Next, we construct a distance that is based on the upper bound in Eq.~\eqref{upper_bound}
\begin{align}
    \tilde{d}_F(f,g) := \inf_{\alpha, \beta \in \Lambda} \int_{0}^{1} \int_{0}^{1} \left\| f(\alpha(s,t)) \sqrt{ \det\left( G(\alpha(s,t)) \right)} - g(\beta(s,t)) \sqrt{ \det\left(G(\beta(s,t)) \right)} \right\|  \, ds \, dt.
    \label{integral_frechet}
\end{align}

The distance in Eq.~\eqref{integral_frechet} serves as a natural alternative to the distance in Eq.~\eqref{frechet_type_one}.

\begin{remark}
The square root terms in Eq.~\eqref{integral_frechet} can be re-expressed via the Jacobian vectors as follows
\begin{align*}
    \nonumber \sqrt{ \det\left( G(\alpha(s,t)) \right)} &= \sqrt{ \left| \frac{\partial \alpha(s,t)}{\partial s}  \right|^2 \left| \frac{\partial \alpha(s,t)}{\partial t}  \right|^2 - \left( \frac{\partial \alpha(s,t)}{\partial s} \cdot \frac{\partial \alpha(s,t)}{\partial t}  \right)^2}, \\[1.0ex]
    \sqrt{ \det\left( G(\beta(s,t)) \right)} &= \sqrt{ \left| \frac{\partial \beta(s,t)}{\partial s}  \right|^2 \left| \frac{\partial \beta(s,t)}{\partial t}  \right|^2 - \left( \frac{\partial \beta(s,t)}{\partial s} \cdot \frac{\partial \beta(s,t)}{\partial t}  \right)^2}.
\end{align*}
\end{remark}

\subsection{Speed-Constrained Reparameterizations}
\label{sec:constraints}
\begin{figure}
    \centering
    \includegraphics[width=\linewidth]{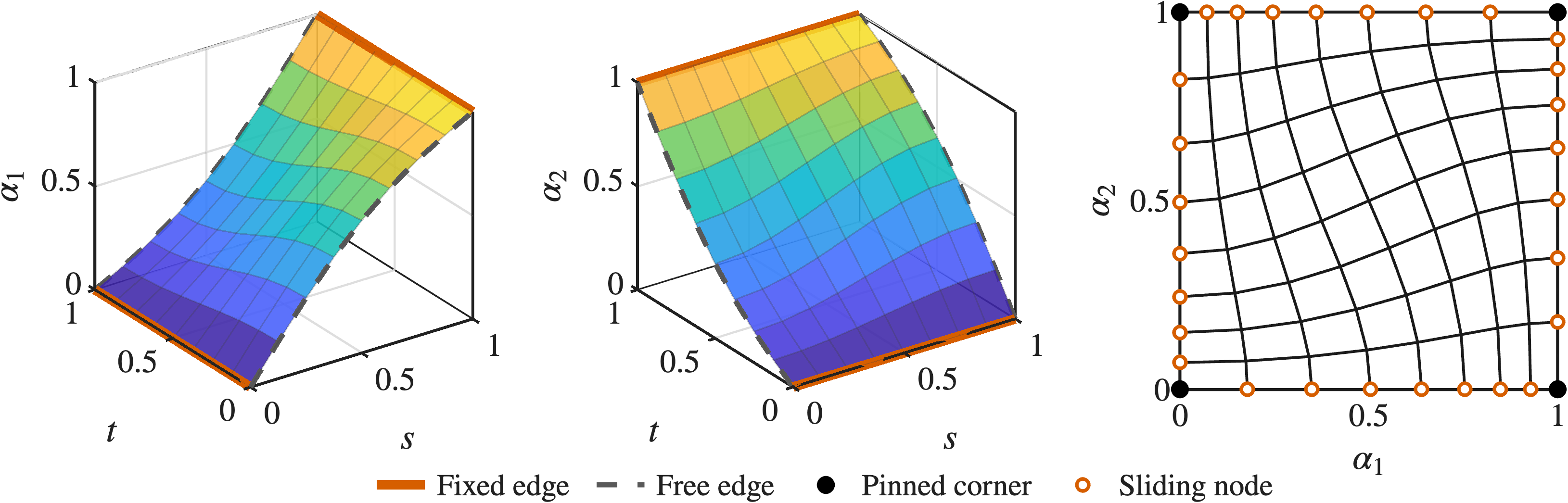}
    \caption{Boundary constraints on $\alpha_1(s,t)$ (left) and $\alpha_2(s,t)$ (middle), and the resulting map $\alpha(s,t)$ (right).}
    \label{fig:boundary constraints}
\end{figure}

In order to simplify computation of the integral Fr\'echet distances, one may restrict  the space of reparameterizations over the domain $[0,1]^2$. Towards this end, we define the restricted space as the set of \emph{speed-constrained}, orientation-preserving homeomorphisms mapping $[0,1]^2\to[0,1]^2$. This space is expressed as 
\begin{align}
    \nonumber \homeo= &\Big\{\alpha(s,t) \, |\, \alpha(s,t): [0,1]^2\to[0,1]^2, \; \det\left(J(\alpha(s,t))\right) > 0, \\[1.0ex] 
     &M \leq \sqrt{\lambda_{\min}(G(\alpha(s,t)))}\leq \sqrt{\lambda_{\max}(G(\alpha(s,t)))}\leq N\Big\}, 
     \label{limited_space}
\end{align}
where $\det\left(J(\alpha(s,t))\right) > 0$ preserves the surface  orientation, and $M \leq 1 \leq N$ are user-defined surface-traversal speed limits. Evidently, in order to enforce the user-specified speed limits, the eigenvalues of the Gram matrix $G(\alpha(s,t))$ must be computed. Since $G(\alpha(s,t))$ is a symmetric positive-definite matrix, the Rayleigh-Ritz theorem guarantees that for any non-zero vector $v\in\mathbb{R}^2$
\begin{align}
    \lambda_{\min}(G(\alpha(s,t)))\|v\|^2\leq v^\top G(\alpha(s,t))v\leq\lambda_{\max}(G(\alpha(s,t)))\|v\|^2.
    \label{eigen_bound}
\end{align}
Recalling that $G(\alpha(s,t))=J(\alpha(s,t))^\top J(\alpha(s,t))$, the characteristic equation of $G(\alpha(s,t))$ is formulated as
\begin{align*}
    \lambda^2-\lambda\left(\left|\frac{\partial\alpha}{\partial s}\right|^2 +\left|\frac{\partial\alpha}{\partial t}\right|^2 \right)+\left(\left|\frac{\partial\alpha}{\partial s}\right|^2\left|\frac{\partial\alpha}{\partial t}\right|^2 -\left(\frac{\partial\alpha}{\partial s} \cdot\frac{\partial\alpha}{\partial t}\right)^2\right)=0.
\end{align*}
In turn, the minimum and maximum eigenvalues become
\begin{align*}
    \lambda_{\min} &= \frac{\left(\left|\frac{\partial\alpha}{\partial s}\right|^2 +\left|\frac{\partial\alpha}{\partial t}\right|^2 \right)-\sqrt{\left(\left|\frac{\partial\alpha}{\partial s}\right|^2 +\left|\frac{\partial\alpha}{\partial t}\right|^2 \right)^2-4\left(\left|\frac{\partial\alpha}{\partial s}\right|^2\left|\frac{\partial\alpha}{\partial t}\right|^2 -\left(\frac{\partial\alpha}{\partial s} \cdot\frac{\partial\alpha}{\partial t}\right)^2\right)}}{2},\\[1.0ex]
    \lambda_{\max} &= \frac{\left(\left|\frac{\partial\alpha}{\partial s}\right|^2 +\left|\frac{\partial\alpha}{\partial t}\right|^2 \right)+\sqrt{\left(\left|\frac{\partial\alpha}{\partial s}\right|^2 +\left|\frac{\partial\alpha}{\partial t}\right|^2 \right)^2-4\left(\left|\frac{\partial\alpha}{\partial s}\right|^2\left|\frac{\partial\alpha}{\partial t}\right|^2 -\left(\frac{\partial\alpha}{\partial s} \cdot\frac{\partial\alpha}{\partial t}\right)^2\right)}}{2}.
\end{align*}
Alternatively, the discriminant can be refactored as a sum of two squares. Doing so prevents roundoff errors from shifting the square-root argument negative. The refactored eigenvalues  become
\begin{align*}
    \lambda_{\min} &= \frac{\left(\left|\frac{\partial\alpha}{\partial s}\right|^2 +\left|\frac{\partial\alpha}{\partial t}\right|^2 \right)-\sqrt{\left(\left|\frac{\partial\alpha}{\partial s}\right|^2 -\left|\frac{\partial\alpha}{\partial t}\right|^2 \right)^2+4\left(\frac{\partial\alpha}{\partial s} \cdot\frac{\partial\alpha}{\partial t}\right)^2}}{2}, \\[1.0ex]
    \lambda_{\max} &= \frac{\left(\left|\frac{\partial\alpha}{\partial s}\right|^2 +\left|\frac{\partial\alpha}{\partial t}\right|^2 \right)+\sqrt{\left(\left|\frac{\partial\alpha}{\partial s}\right|^2 -\left|\frac{\partial\alpha}{\partial t}\right|^2 \right)^2+4\left(\frac{\partial\alpha}{\partial s} \cdot\frac{\partial\alpha}{\partial t}\right)^2}}{2}. 
\end{align*}
Substituting $\lambda_{\min}$ and $\lambda_{\max}$ back into the eigenvalue bounds (Eq.~\eqref{limited_space}) establishes a continuous, non-linear system of inequalities over $[0,1]^2$
\begin{align}
   &M \leq \sqrt{ \frac{\left(\left|\frac{\partial\alpha}{\partial s}\right|^2 +\left|\frac{\partial\alpha}{\partial t}\right|^2 \right)-\sqrt{\left(\left|\frac{\partial\alpha}{\partial s}\right|^2 -\left|\frac{\partial\alpha}{\partial t}\right|^2 \right)^2+4\left(\frac{\partial\alpha}{\partial s} \cdot\frac{\partial\alpha}{\partial t}\right)^2}}{2}} \label{lower_speed_constraint} \\[1.0ex]
   &\leq \sqrt{\frac{\left(\left|\frac{\partial\alpha}{\partial s}\right|^2 +\left|\frac{\partial\alpha}{\partial t}\right|^2 \right)+\sqrt{\left(\left|\frac{\partial\alpha}{\partial s}\right|^2 -\left|\frac{\partial\alpha}{\partial t}\right|^2 \right)^2+4\left(\frac{\partial\alpha}{\partial s} \cdot\frac{\partial\alpha}{\partial t}\right)^2}}{2}} \leq N. \label{upper_speed_constraint}
\end{align}
%
%Furthermore, the speed limits defining $\homeo$ are governed entirely by $\frac{\partial\alpha}{\partial s}$ and $\frac{\partial\alpha}{\partial t}$.
%
The orientation preserving criterion can be written as 
\begin{align}
    \det\left(J(\alpha(s,t))\right) > 0,
    \label{orientation_constraint}
\end{align}
or equivalently
\begin{align*}
    \frac{\partial \alpha_1}{\partial s} \frac{\partial \alpha_2}{\partial t} - \frac{\partial \alpha_2}{\partial s} \frac{\partial \alpha_1}{\partial t} > 0 \implies \frac{\partial \alpha_1}{\partial s} \frac{\partial \alpha_2}{\partial t} > \frac{\partial \alpha_2}{\partial s} \frac{\partial \alpha_1}{\partial t}.
\end{align*}
Finally, in order to ensure that $\alpha(s,t)$ maps $[0,1]^2 \rightarrow [0,1]^2$, we require that
\begin{align}
    \forall t\in [0,1], \quad & \alpha_1(0,t)=0, \quad \alpha_1(1,t)=1, \label{bc_1} \\
    \forall s\in [0,1], \quad & \alpha_2(s,0)=0, \quad \alpha_2(s,1)=1. \label{bc_2} 
\end{align}
Together, these conditions pin the four corners of $[0,1]^2$ while allowing interior boundary points to slide along the edges, as illustrated in Figure~\ref{fig:boundary constraints}.

%\textcolor{red}{add side by side figure of two ramp functions here}
% %
% \begin{align}
%     &\exists (s_1,t_1) \; \text{and} \; (s_2,t_2) \quad \text{such that} \quad \alpha_a(s_1,t_1) = 0, \quad \alpha_a(s_2,t_2) = 1, \\[1.0ex]
%     &\exists (s_3,t_3) \; \text{and} \; (s_4,t_4) \quad \text{such that} \quad \alpha_b(s_3,t_3) = 0, \quad \alpha_b(s_4,t_4) = 1.
% \end{align}

% \begin{align}
%     &\exists t_1 \; \text{and} \; t_2 \quad \text{such that} \quad \alpha(t_1) = 0, \qquad \alpha(t_2) = 1.
% \end{align}

\section{Analysis of Integral Fr\'echet Distances}
\label{sec:metric_analysis}

In this section, we examine the integral Fr\'echet distances in Eqs.~\eqref{frechet_type_one} and \eqref{integral_frechet}. We assess each distance, and determine whether or not it satisfies the mathematical requirements of a metric (see Section~\ref{sec:distance_requirements}).

\subsection{Analysis of Formulation I}

The integral Fr\'echet distance in Eq.~\eqref{frechet_type_one} satisfies non-negativity and symmetry, by inspection. In addition, the identity of indiscernibles is satisfied in accordance with the following notion of \emph{reparameterization equivalence}. In particular, we consider two surfaces $f(s,t) \in \mathcal{S}$ and $g(s,t) \in \mathcal{S}$ equivalent, if there exist reparameterizations $\varphi(s,t)$ and $\varrho(s,t)$ in $\Lambda$, such that
\begin{align*}
    f(\varphi(s,t)) = g(\varrho(s,t)).
\end{align*}
Finally, we can show that the integral Fr\'echet distance in Eq.~\eqref{frechet_type_one} satisfies a hybrid variant of the triangle inequality. This fact is established in the following lemma.  

\begin{lemma} \label{lem:hybrid_triangle}
    Consider surfaces $f(s,t) \in \mathcal{S}$, $g(s,t) \in \mathcal{S}$, and $h(s,t) \in   \mathcal{S}$. The following hybrid triangle inequality holds for the integral Fr\'echet distance defined in Eq.~\eqref{frechet_type_one}
    \begin{align*}
    \hat{d}_F(f,h) \leq C(M,N) \left(\hat{d}_F\left(f,g\right) + \hat{d}_F\left(g,h\right) \right) + \mathcal{E}(g),
    \end{align*}
    where $C$ is a constant
    \begin{align}
        C(M,N) := \frac{N^2}{M^2} \left( \frac{N^2+M^2}{2M^2} \right),
        \label{constant_hybrid}
    \end{align}
    $\mathcal{E}(g)$ is an additive-offset function
    \begin{align}
        \mathcal{E}(g) := \frac{N^2}{M^2} \sup_{\gamma,\delta \in \homeo} \int_{0}^{1} \int_{0}^{1} \left\| g(\gamma(s,t)) - g(\delta(s,t))\right\| \sqrt{ \det\left( G(\gamma(s,t)) +  G(\delta(s,t)) \right)}   ds \, dt,
        \label{offset_hybrid}
    \end{align}
    and where $M$ and $N$ are the lower and upper speed limits on surface traversal---see Eq.~\eqref{limited_space}.
\end{lemma}

\begin{proof}
        The proof appears in Appendix~\ref{sec:proof_lemma_hybrid}.
\end{proof}

\subsection{Analysis of Formulation II}
Let us analyze the integral Fr\'echet distance in Eq.~\eqref{integral_frechet}. Similar to the distance in Eq.~\eqref{frechet_type_one}, non-negativity and symmetry are satisfied by inspection. The identity of indiscernibles is also satisfied by the notion of \emph{speed-weighted reparameterization equivalence}. Two surfaces $f(s,t)\in\mathcal{S}$ and $g(s,t)\in\mathcal{S}$ are deemed equivalent if reparameterizations $\varphi(s,t)$ and $\varrho(s,t)$ exist in $\Lambda$, such that
\begin{align*}
    \sqrt{\det\left(G(\varphi(s,t))\right)}f(\varphi(s,t)) = \sqrt{\det\left(G(\varrho(s,t))\right)}g(\varrho(s,t)).
\end{align*}
Lastly, we show that the integral Fr\'echet distance in Eq.~\eqref{integral_frechet} satisfies the additive-offset triangle inequality in the following lemma.

\begin{lemma} \label{lem:additive_triangle}
Consider surfaces $f(s,t) \in \mathcal{S}$, $g(s,t) \in \mathcal{S}$, and $h(s,t) \in   \mathcal{S}$. The following additive-offset triangle inequality holds for the integral Fr\'echet distance defined in Eq.~\eqref{integral_frechet}
    \begin{align}
        \tilde{d}_F\left(f,h\right) \leq \tilde{d}_F\left(f,g\right) + \tilde{d}_F\left(g,h\right) + \mathcal{E}(g),
        \label{offset_triangle_simplified}
    \end{align}
    where the additive-offset is given by 
    \begin{align}
        \mathcal{E}(g) := \sup_{\gamma,\delta \in \homeo} \int_{0}^{1} \int_{0}^{1} \left\| g(\gamma(s,t)) \sqrt{ \det\left( G(\gamma(s,t)) \right)} - g(\delta(s,t)) \sqrt{ \det\left( G(\delta(s,t)) \right)} \right\|  ds \, dt.
        \label{offset_simplified}
    \end{align}

\end{lemma}
\begin{proof}
    The proof appears in Appendix~\ref{sec:proof_lemma_additive}.
\end{proof}

\section{Numerical Results}
\label{sec:numerical_results}

\subsection{Numerical Setup}
\label{sec:numerical_setup}
In this section, we discuss how the integral Fr\'echet distance formulations (Eqs.~\eqref{frechet_type_one} and \eqref{integral_frechet}) are computed and tested. Towards this end, we must define  surface geometries for testing purposes. In addition, we must define integration schemes, discretize the reparameterizations, enforce speed-limit and orientation constraints, and solve the resulting nonlinear optimization problems.

%Across our numerical experiments, we evaluate both integral Fr\'echet distance formulations on parameterized B\'ezier surfaces.

\subparagraph{Surface Geometries}
B\'ezier surfaces provide smooth polynomial geometries defined by grids of control points. 
%We also considered alternative representations such as B-splines or NURBS surfaces; however, they require knot vectors and rational weights that add an unnecessary layer of complexity for demonstrating the behavior of these distance formulations. 
Each tensor-product B\'ezier surface is given by
\begin{align*}
    B(s,t) =  \sum_{i=0}^m\sum_{j=0}^n \binom{m}{i}(1-t)^{m-i}t^i \binom{n}{j}(1-s)^{n-j}s^j p_{i,j}, \qquad 0\le s,t\le 1,
\end{align*}
where $n$ and $m$ are polynomial degrees in $s$ and $t$, respectively, and each $p_{i,j} \in \mathbb{R}^3$ is a control point in the $(m+1) \times (n+1)$ grid of control points. In order to keep our notation consistent with earlier sections, we relabel two B\'ezier surfaces $B_1(s,t)$ and $B_2(s,t)$ as $f(s,t)=B_1(s,t)$ and $g(s,t)=B_2(s,t)$. 

\subparagraph{Norm and Integration Scheme}
In order to compute the integral Fr\'echet distance between $f$ and $g$, we require a definition for the generic norms $\left\| \cdot \right\|$ which appear in Eqs.~\eqref{frechet_type_one} and \eqref{integral_frechet}. For this purpose, we adopt the standard $L_2$ Euclidean norm. Thereafter, we approximate the integrals in each formulation using a two-dimensional tensor-product quadrature rule. For the sake of accuracy and efficiency, we found that a $10 \times 10$-point Gauss-Legendre rule was sufficient.

\subparagraph{Surface Reparameterization}
We discretize the reparameterizations $\alpha=[\alpha_1 \; \alpha_2]^\top$ and $\beta=[\beta_1 \; \beta_2]^\top$. Specifically, we place $K_s$ uniformly spaced nodes along the $s$-direction and $K_t$ uniformly spaced nodes along the $t$-direction, forming a $K_s \times K_t$ grid over $[0,1]^2$ composed of $(K_s-1)(K_t-1)$ cells. In our tests, each reparameterization component was discretized on a $16\times16$ uniform grid, comprised of $15\times15=225$ cells. We approximate each of the 4 components ($\alpha_1,\alpha_2,\beta_1,\beta_2$) using piecewise bilinear Lagrange polynomials that interpolate nodal coefficient matrices $A_1,A_2,B_1,B_2 \in \mathbb{R}^{K_s\times K_t}$ at the grid nodes, resulting in $4\times 16 \times 16 = 1024$ coefficients. The piecewise bilinear Lagrange polynomials give direct control over the mapping on every cell, allowing us to enforce orientation preservation and speed-limit constraints on the coefficients. Furthermore, evaluating the surface integrals requires the values and partial derivatives of $\alpha$ and $\beta$ at the quadrature points. When these points do not coincide with the grid nodes, we use the bilinear polynomials to interpolate between adjacent coefficients.

\subparagraph{Optimization Problem}
We can now frame the computation of the integral Fr\'echet distances in Eqs.~\eqref{frechet_type_one} and \eqref{integral_frechet} as nonlinear constrained optimization problems. Specifically, each problem takes the following form:

\begin{enumerate}
    \item A nonlinear objective function corresponding to Formulation~I (Eq.~\eqref{frechet_type_one}) or Formulation~II (Eq.~\eqref{integral_frechet}),
    \item $4 K_s K_t$ total coefficients given by the nodal coefficient matrices $A_1, A_2, B_1, B_2 \in \mathbb{R}^{K_s \times K_t}$,
    \item Linear equality constraints enforcing Eqs.~\eqref{bc_1} and~\eqref{bc_2} on the coefficients,
    \item Nonlinear inequality constraints that enforce speed limits (Eqs.~\eqref{lower_speed_constraint} and~\eqref{upper_speed_constraint}) and orientation (Eq.~\eqref{orientation_constraint}) on the coefficients. 
\end{enumerate}

%We note that the nonlinear inequality constraints enforce the orientation-preservation condition ($\det(J)>0$) and the lower and upper speed limits established in Section~\ref{sec:constraints}. We apply these conditions at the corners of every cell rather than at the quadrature points. At each corner, we form the Gram matrix $G=J^\top J$, compute $\det(J)$, and evaluate the eigenvalues of $G$ analytically. Across both $\alpha$ and $\beta$, these three corner conditions yield $24(K_s-1)(K_t-1)$ nonlinear inequality constraints. Under our specific parameters, these corner conditions result in $5400$ nonlinear inequality constraints.

We solve the resulting optimization problems using MATLAB's implementation of the Interior-Point method. This method handles problems with nonlinear objective functions and nonlinear inequality constraints by incorporating the constraints into the objective functions via a logarithmic barrier. The optimization terminates when the Karush-Kuhn-Tucker optimality conditions and maximum constraint violations fall below $10^{-6}$, or when the step size falls below $10^{-8}$. 

\begin{figure}[h!]
    \centering
    \includegraphics[width=0.8\linewidth]{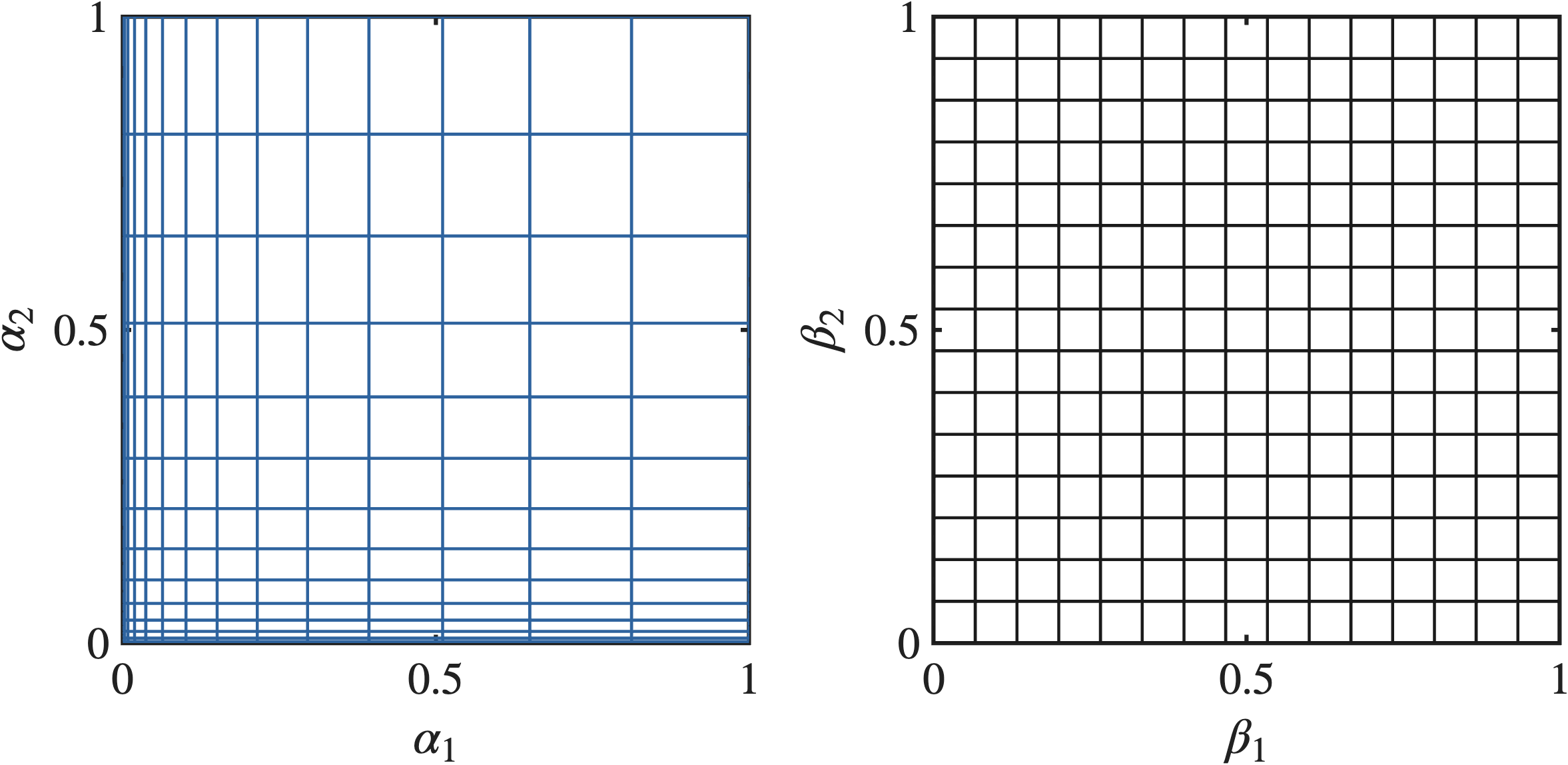}
    \caption{Initial guess example: $\alpha(s,t)$ with $a=3.0117894$ and distortion visualized using grid lines (left), and $\beta(s,t)$ with distortion visualized using grid lines (right).} 
    \label{fig:power_sweep}
\end{figure}

\subparagraph{Initial Guesses}
The Interior-Point method can converge to different local minima depending on its starting point. We reduce this sensitivity to initial conditions by solving each optimization problem across a sweep of distinct initial reparameterizations, and selecting the feasible solution with the lowest objective function value. This sweep is generated by initializing $\alpha$ and $\beta$ using the following family of power functions
\begin{align*}
    \alpha(s,t) = [s^a \; t^a]^\top, \qquad \beta(s,t) = [s \; t]^\top.
\end{align*}
In order to generate our range of initial guesses, we evaluated $a$ over 40 values in the interval $[0.1,4.0]$. Figure~\ref{fig:power_sweep} illustrates one of these initial guesses.

%the power sweep alongside sample initial grids for $\alpha$ and $\beta$

\subsection{Triangle Inequality Demonstration}
\begin{figure}
    \centering
    \includegraphics[width=\linewidth]{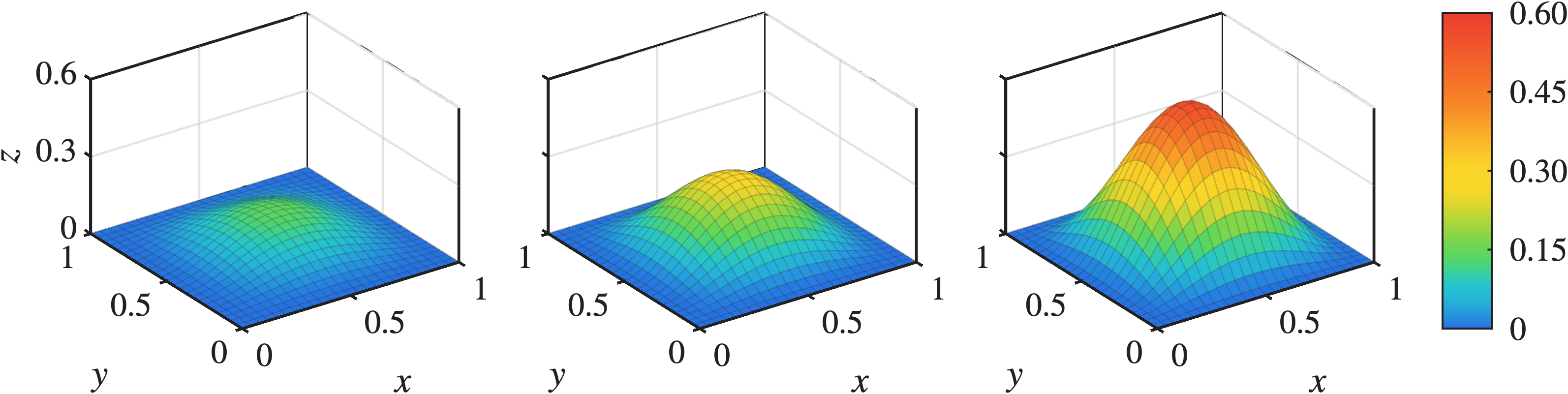}
    \caption{Visualization of the B\'ezier test surfaces: $g_A$ (left), $g_B$ (middle), and $g_C$ (right).}
    \label{fig:surfaces}
\end{figure}

In this section, we evaluate Formulation~I (Eq.~\eqref{frechet_type_one}) and Formulation~II (Eq.~\eqref{integral_frechet}) on three symmetric B\'ezier surfaces to assess the standard triangle inequality, the hybrid triangle inequality, and the additive-offset triangle inequality. Each surface is a 4th-degree tensor-product B\'ezier surface defined by a $5 \times 5$ grid of control points over $[0,1]^2$. The three surfaces $g_A$, $g_B$, and $g_C$ share the same $x$- and $y$-control-point coordinates, given by the matrices below:
\begin{align*}
    \left\{p_{i,j}^A \right\}_x = \left\{p_{i,j}^B \right\}_x = \left\{p_{i,j}^C \right\}_x &= \begin{bmatrix}
    0 & 0.25  & 0.5  & 0.75 & 1 \\
    0 & 0.25  & 0.5  & 0.75 & 1 \\
    0 & 0.25  & 0.5  & 0.75 & 1 \\
    0 & 0.25  & 0.5  & 0.75 & 1 \\
    0 & 0.25  & 0.5  & 0.75 & 1
    \end{bmatrix}, \\[1.0ex]
    \left\{p_{i,j}^A \right\}_y = \left\{p_{i,j}^B \right\}_y = \left\{p_{i,j}^C \right\}_y &= \begin{bmatrix}
    0      & 0      & 0     & 0     & 0   \\
    0.25   & 0.25   & 0.25  & 0.25  & 0.25 \\
    0.5    & 0.5    & 0.5   & 0.5   & 0.5 \\
    0.75   & 0.75   & 0.75  & 0.75  & 0.75 \\
    1   & 1   & 1   & 1   & 1
    \end{bmatrix}.
\end{align*}
All three surfaces are zero along the boundary of $[0,1]^2$ and differ only in the height of their central peak. The $z$-control-point values for $g_A$, $g_B$, and $g_C$ are given by the matrices below:
\begin{align*}
    \left\{p_{i,j}^A \right\}_z = \begin{bmatrix}
    0 &  0  &  0  &  0 & 0 \\
    0 &  0  &  0  &  0 & 0 \\
    0 &  0  &  1  &  0 & 0 \\
    0 &  0  &  0  &  0 & 0 \\
    0 &  0  &  0  &  0 & 0
    \end{bmatrix}, \qquad
    \left\{p_{i,j}^B \right\}_z = \begin{bmatrix}
    0 &  0  &  0  &  0 & 0 \\
    0 &  0  &  0  &  0 & 0 \\
    0 &  0  &  2  &  0 & 0 \\
    0 &  0  &  0  &  0 & 0 \\
    0 &  0  &  0  &  0 & 0
    \end{bmatrix}, \qquad
    \left\{p_{i,j}^C \right\}_z = \begin{bmatrix}
    0 &  0  &  0  &  0 & 0 \\
    0 &  0  &  0  &  0 & 0 \\
    0 &  0  &  4  &  0 & 0 \\
    0 &  0  &  0  &  0 & 0 \\
    0 &  0  &  0  &  0 & 0
    \end{bmatrix}.
\end{align*}
All three surfaces are symmetric about $(s,t) = (0.5,0.5)$ and attain their maximum heights at that point, with $g_{A}(0.5,0.5)= (0.5,0.5,0.140625)$, $g_{B}(0.5,0.5)= (0.5,0.5,0.281250)$, and $g_{C}(0.5,0.5)= (0.5,0.5, 0.562500)$. Figure~\ref{fig:surfaces} illustrates the resulting surfaces.

\subparagraph{Distances between Surfaces} We compute all pairwise distances between surfaces using Formulation~I (Eq.~\eqref{frechet_type_one}) and Formulation~II (Eq.~\eqref{integral_frechet}) for five speed-limit pairs $(M,N)$: $(1.00,1.00)$, $(0.95,1.05)$, $(0.90,1.11)$, $(0.85,1.18)$, $(0.80,1.25)$. The resulting distances are reported in Tables~\ref{table:f1_distances} and~\ref{table:f2_distances}. \textbf{We note that all tables appear in Section~\ref{sec:tables} of the Appendix}.
At $M=N=1$, the speed constraints in Eq.~\eqref{limited_space} restrict us to $\alpha(s,t) = \beta(s,t) = [s \; t]^\top$. In this baseline case, both formulations reduce to the analytical integral between the two surfaces. As the gap between $M$ and $N$ widens, a larger set of reparameterizations becomes feasible, allowing the optimizer to find smaller integral Fr\'echet distances between each pair of surfaces. Tables~\ref{table:f1_distances} and~\ref{table:f2_distances} confirm this expected behavior, showing that every pairwise distance decreases monotonically under both formulations as $(M,N)$ relaxes from $(1.00,1.00)$ to $(0.80,1.25)$.

\subparagraph{Triangular Differences}
In order to help assess the triangle inequalities, we introduced three \emph{triangular-difference} quantities. These quantities effectively determine the amount (or margin) by which the triangle inequality or its variants are satisfied. A negative margin (negative triangular-difference) means that a triangle inequality is \emph{not} satisfied. A positive/zero margin (positive/zero triangular-difference) means a triangle inequality \emph{is} satisfied.

Rearranging the standard triangle inequality gives the \emph{standard triangular difference}
\begin{align}
    \Delta_\mathrm{stand}(f,h;g) := \left(d(f,g)+d(g,h)\right)-d(f,h).
    \label{eq:delta_stand}
\end{align}
%
%which satisfies $\Delta_\mathrm{stand}(f,h;g) \ge 0$ whenever the standard inequality holds.
Rearranging the hybrid triangle inequality yields the \emph{hybrid triangular difference}
\begin{align}
    \Delta_{\mathrm{hybrid}}(f,h;g) := (C(M,N)\left(d(f, g) + d(g, h)\right) + \mathcal{E}(g)) - d(f, h),
    \label{eq:delta_hybrid}
\end{align}
where $C(M,N)$ and $\mathcal{E}(g)$ are defined in Eqs.~\eqref{constant_hybrid} and~\eqref{offset_hybrid}. Finally, rearranging the additive-offset triangle inequality yields the \emph{offset triangular difference}
\begin{align}
    \Delta_{\mathrm{offset}}(f,h;g) &:= (d(f,g) + d(g,h) + \mathcal{E}(g)) - d(f,h),
    \label{eq:delta_offset}
\end{align}
where $\mathcal{E}(g)$ is given by Eq.~\eqref{offset_simplified}. %Similarly the hybrid and additive-offset triangle inequalities hold whenever $\Delta_{\mathrm{hybrid}}(f,h;g)\ge0$ and $\Delta_{\mathrm{offset}}(f,h;g)\ge0$, respectively. 

In what follows, we compute $\Delta_{\mathrm{stand}}$, $\Delta_{\mathrm{hybrid}}$, and $\Delta_{\mathrm{offset}}$ across all three permutations of $g_A, g_B$, and $g_C$ to assess whether the standard, hybrid, and additive-offset triangle inequalities are satisfied.

\subparagraph{Assessment of Triangle Inequalities}
Tables~\ref{table:f1_stand} and~\ref{table:f2_stand} assess whether both formulations satisfy the standard triangle inequality. The general answer is no. The formulations satisfy the standard inequality only when $M=1$ and $N=1$, as all values of $\Delta_{\mathrm{stand}}$ are non-negative in this case; however, for every other speed-limit pair $(M,N)$, the standard triangular difference $\Delta_{\mathrm{stand}}(g_A,g_C;g_B)$ becomes negative for both Formulation~I and Formulation~II. Consequently, neither integral Fr\'echet distance consistently satisfies the standard triangle inequality as the speed-limit constraints relax. 

%This result agrees with the analysis in Section~4. 
We now turn our attention to the hybrid and additive-offset triangle inequalities in Lemmas~\ref{lem:hybrid_triangle} and~\ref{lem:additive_triangle}.

Evaluating the hybrid and additive-offset triangle inequalities requires computing the additive offset $\mathcal{E}(g)$, defined in Eq.~\eqref{offset_hybrid} for Formulation~I and Eq.~\eqref{offset_simplified} for Formulation~II. Tables~\ref{table:f1_offset_values} and~\ref{table:f2_offset_values} summarize the resulting offsets across all five speed-limit pairs. 

%At $M=1$ and $N=1$, both formulations produce zero offsets, because $\Lambda$ restricts $\gamma$ and $\delta$ to the same uniform reparameterization. As the gap between $M$ and $N$ increases, the offsets grow across all three surfaces in both formulations.

After computing the offsets, we evaluate $\Delta_{\mathrm{hybrid}}$ and $\Delta_{\mathrm{offset}}$ from Eqs.~\eqref{eq:delta_hybrid} and~\eqref{eq:delta_offset}. Tables~\ref{table:f1_hybrid} and~\ref{table:f2_offset} summarize these values. Every entry in both tables is non-negative across all permutations and speed-limit pairs, confirming that Formulation~I satisfies the hybrid triangle inequality (Lemma~\ref{lem:hybrid_triangle}) and Formulation~II satisfies the additive-offset triangle inequality (Lemma~\ref{lem:additive_triangle}). Furthermore, comparing Tables~\ref{table:f1_hybrid} and~\ref{table:f2_offset} shows that $\Delta_{\mathrm{hybrid}} \ge \Delta_{\mathrm{offset}}$ across all tested speed-limit pairs and permutations. This separation grows rapidly as the gap between speed limits widens. This indicates that the additive-offset triangle inequality is (perhaps) a stronger or stricter inequality than the hybrid triangle inequality, based on our experiments.

%because Formulation~I amplifies the right-hand side of the triangle inequality in two ways: the pairwise sum is scaled by $C(M,N)$, which scales as $N^4/M^4$, and the offset $\mathcal{E}(g)$ carries an additional factor of $(N/M)^2$. Formulation~II does not scale the pairwise sum by a speed-dependent factor, yielding a tighter upper bound across the entire range of speed limits.

\begin{remark}
    The variants of the triangle inequality are inexpensive to compute. Although they are more expensive than the standard triangle inequality, they still enable efficient comparisons between surfaces in the same set. In particular, one may simply compute the offset functions $\mathcal{E}(g)$ across all entries in a set, and then choose the entry with the smallest offset. Thereafter, this entry can be used to construct estimates for pairwise distances between all other members of the set. A more detailed discussion of this efficiency argument appears in Section 4.1 of~\cite{liu2027new}.
\end{remark}

%Although the hybrid and additive-offset triangle inequalities hold, evaluating them requires computing the offset $\mathcal{E}(g)$ (Eqs.~\eqref{offset_hybrid} and~\eqref{offset_simplified}), which introduces additional computational effort relative to the standard triangle inequality. This overhead remains modest when comparing a set of $k$ surfaces. One may evaluate $\mathcal{E}(g)$ for each surface in the set ($k$ offset evaluations) and designate the surface with the smallest offset as a reference surface $g_0$, ensuring that the resulting upper bound is as tight as possible. Computing the $k-1$ pairwise distances to $g_0$ then bounds all remaining pairwise distances via Lemma~\ref{lem:hybrid_triangle} or Lemma~\ref{lem:additive_triangle} using $(k-1)+k=2k-1$ total evaluations, reducing the comparison cost from $\mathcal{O}(k^2)$ to  $\mathcal{O}(k)$. At the same time, Tables~\ref{table:f1_distances}--\ref{table:f2_offset} highlight a practical trade-off in selecting $(M,N)$ for surface comparisons. Widening the speed limits grants the optimizer greater freedom to align corresponding surface patches and reduces measured distances, but it also increases $\mathcal{E}(g)$ and---under Formulation~I---rapidly enlarges $C(M,N)$, loosening the resulting distance estimates. Choosing $M$ and $N$ moderately close to $1$ balances alignment flexibility against bound tightness, and because Formulation~II satisfies the stricter additive-offset inequality without a speed-dependent scaling factor, it produces tighter pairwise surface estimates across the entire sweep.

\section{Conclusion}
\label{sec:conclusion}
In this paper, we introduce and compare two integral Fr\'echet distances for parametric surfaces that preserve topological correspondence and orientation, while reducing sensitivity to localized outliers. We define both distances over a restricted reparameterization space $\Lambda$ of orientation-preserving homeomorphisms mapping $[0,1]^2\rightarrow [0,1]^2$ with pinned corners, and sliding boundary edges. Within $\Lambda$, user-defined speed limits $M$ and $N$ bound the square roots of the minimum and maximum eigenvalues of each reparameterization's Gram matrix. Both formulations satisfy non-negativity, symmetry, and the identity of indiscernibles under their respective reparameterization equivalence relations, but neither appears to satisfy the standard triangle inequality. In response, we prove that Formulation~I satisfies a hybrid triangle inequality and Formulation~II satisfies an additive-offset triangle inequality. To our knowledge, this is the first extension of integral Fr\'echet distances and their modified triangle inequalities to parametric surfaces. 
%Because the additive-offset inequality avoids speed-dependent scaling factors, it is stricter than the hybrid inequality, making Formulation~II the preferred distance in this respect.
Numerical experiments on tensor-product B\'ezier surfaces, solved via nonlinear constrained optimization, confirm our analysis. 
%Across all tested configurations, pairwise distances decrease monotonically as speed limits widen, and the standard triangle inequality fails once $M<1$ and $N>1$. Both modified inequalities hold in every case, with Formulation~II consistently yielding tighter bounds. 
Together, these theoretical and numerical results establish a practical, topology-preserving framework for comparing parametric surfaces. We anticipate using the integral distance formulations to compare parametric surfaces for a broad range of practical applications in future work. 

%%
%% Bibliography
%%

%% Please use bibtex, 
\bibliography{./lipics-v2021-sample-article}
%\bibliographystyle{unsrt}
%\bibliography{references}

\section*{AI statement}
We used Google Gemini to search for references. 

% \textcolor{red}{\begin{enumerate}
%     \item Problem
%     \item Applications
%     \begin{itemize}
%         \item Comparisons of MRI scans
%         \item Surface refitting for CAD repair
%     \end{itemize}
%     \item Pointwise distances between surfaces
%     \begin{itemize}
%         \item Hausdorff distance
%         \item Fr\'{e}chet distance
%         \item Our reasons for preferring the Fr\'echet distance
%     \end{itemize}
%     \item Literature review: Fr\'echet distance between surfaces
%     \begin{itemize}
%         \item Triangulated surfaces
%         \item More general surfaces (non-triangulated)
%         \item Computability?
%     \end{itemize}
%     \item Weaknesses of the standard Fr\'echet distance between surfaces
%     \begin{itemize}
%         \item Sensitivity to outliers
%         \item Address this with integral Fr\'echet distance
%     \end{itemize}
%     \item Literature review: integral Fr\'echet distances
%     \begin{itemize}
%         \item Brakatasoulas et al.
%         \item Buchin
%         \item Liu and Williams
%     \end{itemize}
%     \item Contributions of current work
%     \begin{itemize}
%         \item Extending the integral Fr\'echet distance to surfaces
%         \item Enforcing speed limits and additional constraints
%         \item Proving variants of the triangle inequality
%         \item Numerical experiments
%     \end{itemize}
% \end{enumerate}}

% \textcolor{red}{Key question: Can we program a discrete version of the Fr\'echet distance between surfaces for comparison purposes??}

\appendix

\section{Proofs}

\subsection{Proof of Lemma~\ref{lem:hybrid_triangle}}

\label{sec:proof_lemma_hybrid}

\begin{proof}
Let us examine the integral Fr\'echet distance defined in Eq.~\eqref{frechet_type_one}. To simplify our notation, let 
\begin{align*}
    \mu(\alpha,\beta) := \sqrt{ \det\left( G(\alpha(s,t)) + G(\beta(s,t))\right)}.
    \end{align*}
    Since this distance relies on the infimum, the greatest lower bound property guarantees that for any $\varepsilon>0$, we can find trajectories $\aone(s,t), \bone(s,t), \atwo(s,t), \btwo(s,t) \in \homeo$, such that
    \begin{align}
        \nonumber &\inf_{\alpha,\beta \in \homeo} \int_{0}^{1} \int_{0}^{1}  \left\| f(\alpha(s,t))  - g(\beta(s,t)) \right\| \mu(\alpha,\beta) ds \, dt + \frac{\varepsilon}{2} \\[1.0ex]
        &\geq \int_{0}^{1} \int_{0}^{1}  \left\| f(\aone(s,t))  - g(\bone(s,t)) \right\| \mu(\aone,\bone)   ds \, dt, 
        \label{triangle_hybrid_one}
    \end{align}
    and
    \begin{align}
        \nonumber &\inf_{\alpha,\beta \in \homeo} \int_{0}^{1}\int_{0}^{1}  \left\| g(\alpha(s,t))  - h(\beta(s,t)) \right\| \mu(\alpha,\beta) ds \, dt + \frac{\varepsilon}{2} \\[1.0ex]
        &\geq \int_{0}^{1} \int_{0}^{1} \left\| g(\atwo(s,t))  - h(\btwo(s,t)) \right\| \mu(\atwo,\btwo) ds \, dt.
        \label{triangle_hybrid_two}
    \end{align}
    From the addition of Eqs.~\eqref{triangle_hybrid_one} and \eqref{triangle_hybrid_two}, it follows that
    \begin{align*}
        \nonumber & \inf_{\alpha,\beta \in \homeo} \int_{0}^{1} \int_{0}^{1}  \left\| f(\alpha(s,t))  - g(\beta(s,t)) \right\| \mu(\alpha,\beta) ds \, dt \\[1.0ex]
        \nonumber &+ \inf_{\alpha,\beta \in \homeo} \int_{0}^{1}\int_{0}^{1}  \left\| g(\alpha(s,t))  - h(\beta(s,t)) \right\| \mu(\alpha,\beta) ds \, dt + \varepsilon \\[1.0ex]
        \nonumber &\geq \int_{0}^{1} \int_{0}^{1}  \left\| f(\aone(s,t))  - g(\bone(s,t)) \right\| \mu(\aone,\bone)   ds \, dt \\[1.0ex]
        &+ \int_{0}^{1} \int_{0}^{1} \left\| g(\atwo(s,t))  - h(\btwo(s,t)) \right\| \mu(\atwo,\btwo) ds \, dt,
    \end{align*}
    which simplifies to
    \begin{align}
         \nonumber & \hat{d}_F\left(f,g\right) + \hat{d}_F\left(g,h\right) + \varepsilon \\[1.0ex]
         \nonumber & \geq \int_{0}^{1} \int_{0}^{1}  \left\| f(\aone(s,t))  - g(\bone(s,t)) \right\| \mu(\aone,\bone)   ds \, dt \\[1.0ex]
        &+ \int_{0}^{1} \int_{0}^{1} \left\| g(\atwo(s,t))  - h(\btwo(s,t)) \right\| \mu(\atwo,\btwo) ds \, dt.
         \label{triangle_hybrid_three}
    \end{align}
    The terms involving $g(\bone(s,t))$ and $g(\atwo(s,t))$ in the expression (above) can be refactored by adding to both sides of Eq.~\eqref{triangle_hybrid_three} the \emph{offset}
    \begin{align*}
        \frac{2M^2}{N^2 + M^2} \int_{0}^{1} \int_{0}^{1}  \left\|g(\bone(s,t)) - g(\atwo(s,t)) \right\|  \mu(\bone,\atwo) ds \, dt. 
    \end{align*}
    This produces
    \begin{align}
        \nonumber & \hat{d}_F\left(f,g\right) + \hat{d}_F\left(g,h\right) + \frac{2M^2}{N^2 + M^2} \int_{0}^{1} \int_{0}^{1}  \left\|g(\bone(s,t)) - g(\atwo(s,t)) \right\|  \mu(\bone,\atwo) ds \, dt +\varepsilon \\[1.0ex]
        \nonumber & \geq \int_{0}^{1} \int_{0}^{1}  \left\| f(\aone(s,t))  - g(\bone(s,t)) \right\| \mu(\aone,\bone)   ds \, dt + \int_{0}^{1} \int_{0}^{1} \left\| g(\atwo(s,t))  - h(\btwo(s,t)) \right\| \mu(\atwo,\btwo) ds \, dt \\[1.0ex]
        &+\frac{2M^2}{N^2 + M^2} \int_{0}^{1} \int_{0}^{1}  \left\|g(\bone(s,t)) - g(\atwo(s,t)) \right\|  \mu(\bone,\atwo) ds \, dt. 
        \label{triangle_hybrid_part}
    \end{align}
    From here, moving forward requires the identities
    \begin{align}
        \mu(\alpha,\beta) &\geq  \frac{2M^2}{N^2 + M^2} \mu(\alpha,\gamma), \qquad &&\forall \alpha, \beta, \gamma \in \homeo \label{arc_length_one} \\[1.0ex]
        \mu(\alpha,\beta) &\geq \frac{M^2}{N^2} \mu(\gamma,\delta), \qquad &&\forall \alpha, \beta, \gamma, \delta \in \homeo. \label{arc_length_two}
    \end{align}
    We can obtain Eq.~\eqref{arc_length_one} by introducing the ratio 
    \begin{align}
        \frac{\mu(\alpha,\beta)^2}{\mu(\alpha,\gamma)^2} = \frac{\det\left(G(\alpha(s,t))+G(\beta(s,t))\right)}{\det\left(G(\alpha(s,t))+G(\gamma(s,t))\right)} \geq \frac{\det\left(G(\alpha(s,t))+M^2I\right)}{\det\left(G(\alpha(s,t))+N^2I\right)},
        \label{rat_one}
    \end{align}
    where the inequality in Eq.~\eqref{rat_one} follows from the speed limits on the eigenvalues of $G(\beta(s,t))$ and $G(\gamma(s,t))$. Specifically, the lower speed limit ensures that the minimum eigenvalue of $G(\beta(s,t))$ is at least $M^2$. The Rayleigh quotient dictates that for any non-zero vector $v$,
    \begin{align*}
        v^\top G(\beta(s,t))v\geq M^2 \|v\|^2,
    \end{align*}
    see Eq.~\eqref{eigen_bound}.
    As a result, the matrix satisfies the Loewner partial ordering,
    \begin{align*}
        G(\beta(s,t)) \succeq M^2I.
    \end{align*}
    Since $G(\alpha(s,t))$ is a positive definite matrix, adding it to both sides preserves the ordering and gives
    \begin{align*}
        G(\alpha(s,t)) + G(\beta(s,t)) \succeq G(\alpha(s,t)) + M^2I.
    \end{align*}
    For positive definite matrices, $A \succeq B$ implies $\det(A)\geq \det(B)$. Applying this property provides a lower bound for the numerator in Eq.~\eqref{rat_one} such that
    \begin{align*}
        \mu(\alpha, \beta)^2 = \det\left(G(\alpha(s,t)) + G(\beta(s,t))\right) \geq \det\left(G(\alpha(s,t)) + M^2 I\right).
    \end{align*}
    A similar argument can be applied to the denominator in Eq.~\eqref{rat_one}
    \begin{align*}
        \mu(\alpha, \gamma)^2 = \det\left(G(\alpha(s,t)) + G(\gamma(s,t))\right) \leq \det\left(G(\alpha(s,t)) + N^2 I\right).
    \end{align*}
    Let $\lambda_1$ and $\lambda_2$ denote the eigenvalues of $G(\alpha(s,t))$. Consequently, the right hand side of Eq.~\eqref{rat_one} can be expanded as
    \begin{align}
        \frac{\det\left(G(\alpha(s,t))+M^2I\right)}{\det\left(G(\alpha(s,t))+N^2I\right)}=\frac{(\lambda_1+M^2)(\lambda_2+M^2)}{(\lambda_1+N^2)(\lambda_2+N^2)}=\mathcal{G}(\lambda_1)\mathcal{G}(\lambda_2),
        \label{G_prod}
    \end{align}
    where the function $\mathcal{G}$ is defined as
    \begin{align*}
        \mathcal{G}(\lambda)\equiv\frac{\lambda+M^2}{\lambda+N^2}.
    \end{align*}
    Taking the derivative with respect to $\lambda$ results in 
    \begin{align*}
        \mathcal{G}'(\lambda) = \frac{(\lambda+N^2)-(\lambda+M^2)}{(\lambda+N^2)^2}=\frac{N^2-M^2}{(\lambda+N^2)^2}\geq 0.
    \end{align*}
    Since $\mathcal{G}'(\lambda)\geq0$, $\mathcal{G}$ is non-decreasing. Therefore, the minimum is attained when $\lambda=M^2$. Evaluating Eq.~\eqref{G_prod} at this minimum yields
    \begin{align*}
        \mathcal{G}(M^2)\mathcal{G}(M^2)=\left(\frac{2M^2}{M^2+N^2}\right)^2.
    \end{align*}
    Substituting this minimum into Eq.~\eqref{rat_one} establishes the desired lower bound
    \begin{align}
        \frac{\det\left(G(\alpha(s,t))+G(\beta(s,t))\right)}{\det\left(G(\alpha(s,t))+G(\gamma(s,t))\right)} \geq \left(\frac{2M^2}{M^2+N^2}\right)^2.
        \label{rat_two}
    \end{align}
    Taking the square root of both sides of Eq.~\eqref{rat_two} recovers the identity in Eq.~\eqref{arc_length_one}.

    The second identity (Eq.~\eqref{arc_length_two}) follows from the ratio
    \begin{align}
        \frac{\mu(\alpha,\beta)^2}{\mu(\gamma,\delta)^2} = 
        \frac{\det\left(G(\alpha(s,t))+G(\beta(s,t))\right)}{\det\left(G(\gamma(s,t))+G(\delta(s,t))\right)} \geq \frac{\det\left(M^2I+M^2I\right)}{\det\left(N^2I+N^2I\right)}=\frac{4M^4}{4N^4}=\frac{M^4}{N^4}.
        \label{rat_three}
    \end{align}
    This lower bound is formed by minimizing the numerator and maximizing the denominator. Upon taking the square root of both sides of Eq.~\eqref{rat_three}, we obtain Eq.~\eqref{arc_length_two}.

    We can now substitute the identities above (Eqs.~\eqref{arc_length_one} and~\eqref{arc_length_two}) into Eq.~\eqref{triangle_hybrid_part} in order to obtain
    \begin{align}
    \nonumber &\hat{d}_F\left(f,g\right) + \hat{d}_F\left(g,h\right) + \frac{2M^2}{N^2 + M^2} \int_{0}^{1} \int_{0}^{1}  \left\|g(\bone(s,t)) - g(\atwo(s,t)) \right\| \mu(\bone,\atwo) ds\,dt + \varepsilon \\[1.0ex]
    \nonumber & \geq \frac{2M^2}{N^2 + M^2} \Bigg[ \int_{0}^{1} \int_{0}^{1} \left\| f(\aone(s,t))  - g(\bone(s,t)) \right\| \mu(\bone, \atwo) ds \, dt \\[1.0ex]
    \nonumber &+ \int_{0}^{1} \int_{0}^{1} \left\| g(\atwo(s,t))  - h(\btwo(s,t)) \right\| \mu(\bone, \atwo) ds\, dt + \int_{0}^{1}   \int_{0}^{1}  \left\|g(\bone(s,t)) - g(\atwo(s,t)) \right\|  \mu(\bone, \atwo) ds\, dt \Bigg] \\[1.0ex]
    \nonumber &\geq \frac{2M^2}{N^2 + M^2} \int_{0}^{1} \int_{0}^{1}  \left\|f(\aone(s,t)) - h(\btwo(s,t)) \right\|  \mu(\bone,\atwo) ds \, dt \\[1.0ex]
    & \geq \frac{M^2}{N^2} \left(\frac{2M^2}{N^2 + M^2}\right) \int_{0}^{1} \int_{0}^{1}  \left\|f(\aone(s,t)) - h(\btwo(s,t)) \right\|\mu(\aone,\btwo) ds \, dt.
    \label{triangle_hybrid_four}
    \end{align}
    By their standard definitions, the infimum and supremum establish the identities
    \begin{align}
        \nonumber &\sup_{\gamma,\delta \in \homeo} \int_{0}^{1} \int_{0}^{1}  \left\|g(\gamma(s,t)) - g(\delta(s,t)) \right\|  \mu(\gamma,\delta)ds\, dt \\[1.0ex] &\geq \int_{0}^{1} \int_{0}^{1}  \left\|g(\bone(s,t)) - g(\atwo(s,t)) \right\| \mu(\bone,\atwo)ds \, dt, \label{inf_sup_one} \\[1.0ex]
        \nonumber &\inf_{\alpha,\beta \in \homeo} \int_{0}^{1} \int_{0}^{1} \left\|f(\alpha(s,t)) - h(\beta(s,t)) \right\|  \mu(\alpha,\beta) ds\,dt \\[1.0ex] &\leq \int_{0}^{1} \int_{0}^{1}  \left\|f(\aone(s,t)) - h(\btwo(s,t)) \right\| \mu(\aone,\btwo) ds \, dt.  \label{inf_sup_two} 
    \end{align}
    Substituting Eqs.~\eqref{inf_sup_one} and \eqref{inf_sup_two} into Eq.~\eqref{triangle_hybrid_four} collapses the inequality to
    \begin{align*}
        \nonumber & \hat{d}_F(f,g)+\hat{d}_F(g,h)+\frac{2M^2}{N^2+M^2} \sup_{\gamma,\delta\in\homeo}\int_{0}^{1} \int_{0}^{1}  \left\|g(\gamma(s,t)) - g(\delta(s,t)) \right\| \mu(\gamma,\delta) ds\,dt + \varepsilon \\[1.0ex]
        &\geq \frac{M^2}{N^2} \left(\frac{2M^2}{N^2 + M^2}\right) \inf_{\alpha,\beta\in\homeo} \int_{0}^{1} \int_{0}^{1}  \left\|f(\alpha(s,t)) - h(\beta(s,t)) \right\|\mu(\alpha,\beta) ds \, dt,
    \end{align*}
    or in accordance with Eqs.~\eqref{constant_hybrid} and \eqref{offset_hybrid}
    \begin{align}
        C(M,N) \left(\hat{d}_F\left(f,g\right) + \hat{d}_F\left(g,h\right)\right) + \mathcal{E}(g) + \varepsilon \geq \hat{d}_F\left(f,h\right). \label{triangle_hybrid_five}
    \end{align}
    Evaluating the limit as $\varepsilon \rightarrow 0$ in Eq.~\eqref{triangle_hybrid_five} provides the final hybrid triangle inequality.
\end{proof}

\subsection{Proof of Lemma~\ref{lem:additive_triangle}}

\label{sec:proof_lemma_additive}

\begin{proof}

    In order to establish the additive-offset triangle inequality, we apply the definition of the infimum to the integral metric presented in Eq.~\eqref{integral_frechet}. For notational brevity, let $\mu(\alpha)=\sqrt{ \det\left( G(\alpha(s,t)) \right)}$.
    By the definition of the infimum, for any $\varepsilon>0$, there exist reparameterizations $\aone(s,t),\bone(s,t),\atwo(s,t),\btwo(s,t)\in\homeo$ such that
\begin{align}
    \nonumber &\inf_{\alpha,\beta \in \homeo} \int_{0}^{1}\int_{0}^{1} \left\| f(\alpha(s,t)) \mu(\alpha) - g(\beta(s,t)) \mu(\beta) \right\| ds \, dt + \frac{\varepsilon}{2} \\[1.0ex]
    &\geq \int_{0}^{1} \int_{0}^{1} \left\| f(\aone(s,t)) \mu(\aone) - g(\bone(s,t)) \mu(\bone) \right\| ds \, dt,
    \label{triangle_one}
\end{align}
and
\begin{align}
    \nonumber &\inf_{\alpha,\beta \in \homeo} \int_{0}^{1} \int_{0}^{1} \left\| g(\alpha(s,t)) \mu(\alpha) - h(\beta(s,t)) \mu(\beta) \right\| ds \, dt + \frac{\varepsilon}{2} \\[1.0ex]
    &\geq \int_{0}^{1} \int_{0}^{1} \left\| g(\atwo(s,t)) \mu(\atwo) - h(\btwo(s,t)) \mu(\btwo) \right\| ds \, dt.
    \label{triangle_two}
\end{align}
Summing Eqs.~\eqref{triangle_one} and~\eqref{triangle_two} yields
\begin{align*}
    \nonumber &\inf_{\alpha,\beta \in \homeo} \int_{0}^{1}\int_{0}^{1} \left\| f(\alpha(s,t)) \mu(\alpha) - g(\beta(s,t)) \mu(\beta) \right\| ds \, dt \\[1.0ex]
    \nonumber &+\inf_{\alpha,\beta \in \homeo} \int_{0}^{1} \int_{0}^{1} \left\| g(\alpha(s,t)) \mu(\alpha) - h(\beta(s,t)) \mu(\beta) \right\| ds \, dt + \varepsilon \\[1.0ex]
    \nonumber&\geq \int_{0}^{1} \int_{0}^{1} \left\| f(\aone(s,t)) \mu(\aone) - g(\bone(s,t)) \mu(\bone) \right\| ds \, dt \\[1.0ex]
    &+ \int_{0}^{1} \int_{0}^{1} \left\| g(\atwo(s,t)) \mu(\atwo) - h(\btwo(s,t)) \mu(\btwo) \right\| ds \, dt,
\end{align*}
which can be rewritten as
\begin{align}
    \nonumber &\tilde{d}_F\left(f,g\right) + \tilde{d}_F\left(g,h\right) + \varepsilon\\[1.0ex]
    \nonumber &\geq\int_{0}^{1} \int_{0}^{1} \left\| f(\aone(s,t)) \mu(\aone) - g(\bone(s,t)) \mu(\bone) \right\| ds \, dt\\[1.0ex]
    \nonumber&+ \int_{0}^{1} \int_{0}^{1} \left\| g(\atwo(s,t)) \mu(\atwo) - h(\btwo(s,t)) \mu(\btwo) \right\| ds \, dt\\[1.0ex]
    &\geq\int_{0}^{1} \int_{0}^{1} \left\| f(\aone(s,t)) \mu(\aone) - g(\bone(s,t)) \mu(\bone) + g(\atwo(s,t)) \mu(\atwo) - h(\btwo(s,t)) \mu(\btwo) \right\| ds \, dt.
    \label{triangle_three}
\end{align}
On the right hand side of Eq.~\eqref{triangle_three}, the terms $g(\bone(s,t)) \mu(\bone)$ and $g(\atwo(s,t)) \mu(\atwo)$ must be eliminated. To achieve this, we add the term below to both sides of Eq.~\eqref{triangle_three}
\begin{align*}
    \int_{0}^{1} \int_{0}^{1} \left\|g(\bone(s,t)) \mu(\bone) - g(\atwo(s,t)) \mu(\atwo)\right\| ds \, dt.
\end{align*}
Incorporating this term gives
%z
\begin{align}
    \nonumber &\tilde{d}_F\left(f,g\right) + \tilde{d}_F\left(g,h\right) + \varepsilon + \int_{0}^{1} \int_{0}^{1} \left\|g(\bone(s,t)) \mu(\bone) - g(\atwo(s,t)) \mu(\atwo)\right\| ds \, dt\\[1.0ex]
    \nonumber&\geq\int_{0}^{1} \int_{0}^{1} \left\| f(\aone(s,t)) \mu(\aone) - g(\bone(s,t)) \mu(\bone) + g(\atwo(s,t)) \mu(\atwo) - h(\btwo(s,t)) \mu(\btwo) \right\| ds \, dt\\[1.0ex]
    \nonumber&+\int_{0}^{1} \int_{0}^{1} \left\|g(\bone(s,t)) \mu(\bone) - g(\atwo(s,t)) \mu(\atwo)\right\| ds \, dt\\[1.0ex]
    &\geq \int_{0}^{1} \int_{0}^{1} \left\| f(\aone(s,t)) \mu(\aone) - h(\btwo(s,t)) \mu(\btwo) \right\| ds \, dt.
    \label{triangle_four}
\end{align}
By the definition of the supremum and infimum, the following identities hold
\begin{align*}
\nonumber&\sup_{\gamma,\delta\in\homeo} \int_{0}^{1} \int_{0}^{1} \left\|g(\gamma(s,t)) \mu(\gamma) - g(\delta(s,t)) \mu(\delta)\right\| ds \, dt\\[1.0ex]
&\geq\int_{0}^{1} \int_{0}^{1} \left\|g(\bone(s,t)) \mu(\bone) - g(\atwo(s,t)) \mu(\atwo)\right\| ds \, dt,\\[1.0ex]
\nonumber & \inf_{\alpha,\beta\in\homeo}\int_{0}^{1} \int_{0}^{1} \left\| f(\alpha(s,t)) \mu(\alpha) - h(\beta(s,t)) \mu(\beta) \right\| ds \, dt\\[1.0ex]
&\leq \int_{0}^{1} \int_{0}^{1} \left\| f(\aone(s,t)) \mu(\aone) - h(\btwo(s,t)) \mu(\btwo) \right\| ds \, dt.
\end{align*}
Finally, we substitute these definitions into Eq.~\eqref{triangle_four}, giving
\begin{align*}
    \nonumber &\tilde{d}_F\left(f,g\right) + \tilde{d}_F\left(g,h\right) + \varepsilon + \sup_{\gamma,\delta\in\homeo} \int_{0}^{1} \int_{0}^{1} \left\|g(\gamma(s,t)) \mu(\gamma) - g(\delta(s,t)) \mu(\delta)\right\| ds \, dt\\[1.0ex]
    &\geq\inf_{\alpha,\beta\in\homeo}\int_{0}^{1} \int_{0}^{1} \left\| f(\alpha(s,t)) \mu(\alpha) - h(\beta(s,t)) \mu(\beta) \right\| ds \, dt,
\end{align*}
or equivalently
    \begin{align}
    \tilde{d}_F\left(f,g\right) + \tilde{d}_F\left(g,h\right) +\varepsilon+ \mathcal{E}(g)\geq \tilde{d}_F\left(f,h\right).
    \label{triangle_five}
    \end{align}
The expression in Eq.~\eqref{offset_triangle_simplified} is obtained by letting $\varepsilon\rightarrow 0$ in Eq.~\eqref{triangle_five}.

\end{proof}

\section{Tables}
\label{sec:tables}

\begin{table}[h!]
    \centering
    \begin{tabular}{l|l|c|c|c}
        $M$ & $N$ & $\hat{d}_F(g_A, g_B)$ & $\hat{d}_F(g_B, g_C)$ & $\hat{d}_F(g_A, g_C)$ \\
        \hline
        1.00 & 1.00 & 0.08000 & 0.16000 & 0.24000 \\
        0.95 & 1.05 & 0.07348 & 0.13916 & 0.21690 \\
        0.90 & 1.11 & 0.06661 & 0.12476 & 0.19587 \\
        0.85 & 1.18 & 0.05994 & 0.11097 & 0.17305 \\
        0.80 & 1.25 & 0.05155 & 0.09894 & 0.15368
    \end{tabular}
    \caption{Formulation~I distances (Eq.~\eqref{frechet_type_one}) between $g_A$, $g_B$, and $g_C$ across speed limits $(M, N)$ with $N = 1/M$.}
    \label{table:f1_distances}
\end{table}

\begin{table}[h!]
    \centering
    \begin{tabular}{l|l|c|c|c}
        $M$ & $N$ & $\tilde{d}_F(g_A, g_B)$ & $\tilde{d}_F(g_B, g_C)$ & $\tilde{d}_F(g_A, g_C)$ \\
        \hline
        1.00 & 1.00 & 0.04000 & 0.08000 & 0.12000 \\
        0.95 & 1.05 & 0.03583 & 0.06886 & 0.10896 \\
        0.90 & 1.11 & 0.03082 & 0.05773 & 0.09663 \\
        0.85 & 1.18 & 0.02581 & 0.04851 & 0.08520 \\
        0.80 & 1.25 & 0.02011 & 0.03831 & 0.07350
    \end{tabular}
    \caption{Formulation~II distances (Eq.~\eqref{integral_frechet}) between $g_A$, $g_B$, and $g_C$ across speed limits $(M, N)$ with $N = 1/M$.}
    \label{table:f2_distances}
\end{table}

\begin{table}[h!]
    \centering
    \begin{tabular}{l|l|c|c|c}
        $M$ & $N$ & $\Delta_{\mathrm{stand}}(g_B, g_C; g_A)$ & $\Delta_{\mathrm{stand}}(g_A, g_C; g_B)$ & $\Delta_{\mathrm{stand}}(g_A, g_B; g_C)$ \\
        \hline
        1.00 & 1.00 & 0.16000 & 0.00000 & 0.32000 \\
        0.95 & 1.05 & 0.15122 & $-0.00426$ & 0.28259 \\
        0.90 & 1.11 & 0.13772 & $-0.00450$ & 0.25401 \\
        0.85 & 1.18 & 0.12202 & $-0.00214$ & 0.22409 \\
        0.80 & 1.25 & 0.10629 & $-0.00319$ & 0.20107
    \end{tabular}
    \caption{Standard triangular differences $\Delta_{\mathrm{stand}}$ (Eq.~\eqref{eq:delta_stand}) for Formulation~I (Eq.~\eqref{frechet_type_one}). Negative entries indicate violations of the standard triangle inequality.}
    \label{table:f1_stand}
\end{table}

\begin{table}[h!]
    \centering
    \begin{tabular}{l|l|c|c|c}
        $M$ & $N$ & $\Delta_{\mathrm{stand}}(g_B, g_C; g_A)$ & $\Delta_{\mathrm{stand}}(g_A, g_C; g_B)$ & $\Delta_{\mathrm{stand}}(g_A, g_B; g_C)$ \\
        \hline
        1.00 & 1.00 & 0.08000 & 0.00000 & 0.16000 \\
        0.95 & 1.05 & 0.07593 & $-0.00427$ & 0.14199 \\
        0.90 & 1.11 & 0.06972 & $-0.00807$ & 0.12354 \\
        0.85 & 1.18 & 0.06249 & $-0.01088$ & 0.10790 \\
        0.80 & 1.25 & 0.05531 & $-0.01509$ & 0.09170
    \end{tabular}
    \caption{Standard triangular differences $\Delta_{\mathrm{stand}}$ (Eq.~\eqref{eq:delta_stand}) for Formulation~II (Eq.~\eqref{integral_frechet}). Negative entries indicate violations of the standard triangle inequality.}
    \label{table:f2_stand}
\end{table}

\begin{table}[h!]
    \centering
    \begin{tabular}{l|l|c|c|c}
        $M$ & $N$ & $\mathcal{E}(g_A)$ & $\mathcal{E}(g_B)$ & $\mathcal{E}(g_C)$ \\
        \hline
        1.00 & 1.00 & 0.00000 & 0.00000 & 0.00000 \\
        0.95 & 1.05 & 0.09199 & 0.09687 & 0.10910 \\
        0.90 & 1.11 & 0.23230 & 0.25018 & 0.27316 \\
        0.85 & 1.18 & 0.48856 & 0.44822 & 0.56378 \\
        0.80 & 1.25 & 0.89343 & 0.80575 & 0.94490
    \end{tabular}
    \caption{Additive offsets $\mathcal{E}(g)$ (Eq.~\eqref{offset_hybrid}) for Formulation~I across speed limits $(M, N)$ with $N = 1/M$.}
    \label{table:f1_offset_values}
\end{table}

\begin{table}[h!]
    \centering
    \begin{tabular}{l|l|c|c|c}
        $M$ & $N$ & $\mathcal{E}(g_A)$ & $\mathcal{E}(g_B)$ & $\mathcal{E}(g_C)$ \\
        \hline
        1.00 & 1.00 & 0.00000 & 0.00000 & 0.00000 \\
        0.95 & 1.05 & 0.14001 & 0.14197 & 0.14568 \\
        0.90 & 1.11 & 0.28420 & 0.29999 & 0.31736 \\
        0.85 & 1.18 & 0.45936 & 0.46348 & 0.49004 \\
        0.80 & 1.25 & 0.62949 & 0.63292 & 0.66310
    \end{tabular}
    \caption{Additive offsets $\mathcal{E}(g)$ (Eq.~\eqref{offset_simplified}) for Formulation~II across speed limits $(M, N)$ with $N = 1/M$.}
    \label{table:f2_offset_values}
\end{table}

\begin{table}[h!]
    \centering
    \begin{tabular}{l|l|c|c|c}
        $M$ & $N$ & $\Delta_{\mathrm{hybrid}}(g_B, g_C; g_A)$ & $\Delta_{\mathrm{hybrid}}(g_A, g_C; g_B)$ & $\Delta_{\mathrm{hybrid}}(g_A, g_B; g_C)$ \\
        \hline
        1.00 & 1.00 & 0.16000 & 0.00000 & 0.32000 \\
        0.95 & 1.05 & 0.34993 & 0.17076 & 0.52256 \\
        0.90 & 1.11 & 0.61245 & 0.42244 & 0.82331 \\
        0.85 & 1.18 & 1.02828 & 0.75247 & 1.29706 \\
        0.80 & 1.25 & 1.65665 & 1.28425 & 1.95457
    \end{tabular}
    \caption{Hybrid triangular differences $\Delta_{\mathrm{hybrid}}$ (Eq.~\eqref{eq:delta_hybrid}) for Formulation~I (Eq.~\eqref{frechet_type_one}). Non-negative entries confirm satisfaction of the hybrid triangle inequality.}
    \label{table:f1_hybrid}
\end{table}

\begin{table}[h!]
    \centering
    \begin{tabular}{l|l|c|c|c}
        $M$ & $N$ & $\Delta_{\mathrm{offset}}(g_B, g_C; g_A)$ & $\Delta_{\mathrm{offset}}(g_A, g_C; g_B)$ & $\Delta_{\mathrm{offset}}(g_A, g_B; g_C)$ \\
        \hline
        1.00 & 1.00 & 0.08000 & 0.00000 & 0.16000 \\
        0.95 & 1.05 & 0.21593 & 0.13770 & 0.28767 \\
        0.90 & 1.11 & 0.35392 & 0.29191 & 0.44089 \\
        0.85 & 1.18 & 0.52185 & 0.45260 & 0.59794 \\
        0.80 & 1.25 & 0.68479 & 0.61784 & 0.75480
    \end{tabular}
    \caption{Offset triangular differences $\Delta_{\mathrm{offset}}$ (Eq.~\eqref{eq:delta_offset}) for Formulation~II (Eq.~\eqref{integral_frechet}). Non-negative entries confirm satisfaction of the additive-offset triangle inequality.}
    \label{table:f2_offset}
\end{table}

\end{document}